\documentclass[aip,pop,reprint,onecolumn,12pt,superscriptaddress,amsmath,amssymb]{revtex4-2}
\usepackage[utf8]{inputenc}
\usepackage[T1]{fontenc}
\usepackage{mathptmx}
\usepackage{graphicx,bm}
\usepackage{microtype}
\usepackage[unicode,hidelinks]{hyperref}
\usepackage{xurl}
\graphicspath{{figures/}}
\newcommand{\MainFigureWidth}{\textwidth}
\hypersetup{pdftitle={Joint WBA-LD-LCS Diagnostics of Toroidally Nonuniform Magnetic Topology and Three-Dimensional LCS Reconstruction in RFP Simulations},pdfauthor={Shunrong Ren, Ping Zhu, Hong Li, Wentan Yan}}
\usepackage{etoolbox}
\usepackage{placeins}
\pretocmd{\section}{\FloatBarrier}{}{}
\pretocmd{\subsection}{\FloatBarrier}{}{}
\AtBeginEnvironment{figure*}{\linespread{1.0}\selectfont}
\begin{document}
\raggedbottom
\title{Joint WBA--LD--LCS Diagnostics of Toroidally Nonuniform Magnetic Topology and Three-Dimensional LCS Reconstruction in RFP Simulations}
\author{Shunrong Ren}
\affiliation{KTX Laboratory and Department of Plasma Physics and Fusion Engineering, University of Science and Technology of China, Hefei, Anhui 230026, China}
\author{Ping Zhu}
\email[Corresponding author: ]{zhup@hust.edu.cn}
\affiliation{State Key Laboratory of Advanced Electromagnetic Engineering and Technology, International Joint Research Laboratory of Magnetic Confinement Fusion and Plasma Physics, School of Electrical and Electronic Engineering, Huazhong University of Science and Technology, Wuhan, Hubei 430074, China}
\affiliation{Department of Nuclear Engineering and Engineering Physics, University of Wisconsin-Madison, Madison, WI 53706, United States of America}
\author{Hong Li}
\email[Corresponding author: ]{honglee@ustc.edu.cn}
\affiliation{KTX Laboratory and Department of Plasma Physics and Fusion Engineering, University of Science and Technology of China, Hefei, Anhui 230026, China}
\author{Wentan Yan}
\affiliation{KTX Laboratory and Department of Plasma Physics and Fusion Engineering, University of Science and Technology of China, Hefei, Anhui 230026, China}
\begin{abstract}
\linespread{1.0}\selectfont
This study develops a joint diagnostics of the representative magnetic topologies in the nonlinear MHD simulations of reversed-field pinch (RFP) plasmas using three complementary approaches: the weighted Birkhoff average (WBA), the Lagrangian-descriptor-like metrics, and the Lagrangian coherent structures (LCS). The results show good spatial correspondence among the features of magnetic topology identified by the three methods. They jointly characterize magnetic topology at different stages of evolution from complementary perspectives: the regularity of field-line trajectories, resonant winding structures and the local redistribution of field-line helicity, and the finite-length separation structures in magnetically chaotic regions. Based on these results, a method is proposed for reconstructing three-dimensional candidate LCS using the field-line mapping from a single reference section and chain-rule relations between the mapping Jacobians. Within the numerically reliable range of mapping, the finite-time Lyapunov exponent (FTLE) fields on neighboring toroidal sections can be reconstructed from reference-section trajectory data, reducing repeated field-line tracing and enabling the construction of three-dimensional candidate LCS. The resulting framework combines complementary magnetic-topology diagnostics with multisection FTLE reconstruction and has the potential to be applied to other magnetic configurations.
\end{abstract}
\keywords{reversed-field pinch; SHAx; weighted Birkhoff average; field-line helicity; Lagrangian coherent structures}
\maketitle
\linespread{1.0}\selectfont
\par\medskip
\begingroup
\footnotesize\noindent
The following article has been submitted to \textit{Physics of Plasmas}.\newline
After it is published, it will be found at \mbox{\url{https://pubs.aip.org/aip/pop}}.\par
\endgroup
\medskip

\section{Introduction}\label{sec:1}

Reversed-field pinch (RFP) plasma typically sustains multiple resistive tearing modes.\cite{ref1} In the conventional multiple-helicity (MH) state, several resonant modes of comparable amplitude overlap, destroying many magnetic surfaces and producing extensive stochastic magnetic-field regions. As the plasma current increases or the secondary-mode amplitudes decrease, the magnetic perturbation spectrum can self-organize into a quasi-single-helicity (QSH) state dominated by a single $m=1$ mode. Experimental and numerical studies show that the QSH formation is usually accompanied by expansion of the dominant magnetic island, weakening of the secondary modes, and a reduction in magnetic stochasticity, which may improve particle and energy confinement.\cite{ref2,ref3,ref4,ref5,ref6} As the ratio of the dominant-mode amplitude to the secondary-mode amplitudes increases further, a single-helical-axis (SHAx) state forms, exhibiting a broader hot helical core and higher thermal content as observed in RFX-mod experiments.\cite{ref3,ref7,ref8} However, even in the SHAx state, complex structures, including residual secondary islands and stochastic field-line regions, may remain around the dominant magnetic island. RFP simulations and studies of Lagrangian coherent structures (LCS) and heat transport show that residual coherent structures in these complex regions may still limit local field-line exchange and support larger temperature gradients or better local confinement.\cite{ref9,ref10,ref11,ref12} RFP magnetic topology also exhibits pronounced three-dimensional features.\cite{ref13,ref14} Numerical studies show that phase-locked $m=1$ modes can produce particle-loss channels localized in the toroidal direction; experiments have identified a fixed phase relationship between the dominant $m/n=1/7$ mode and an $m=0$ mode with the same toroidal mode number.\cite{ref9,ref15} In addition, the coherent superposition of several high-$n$ secondary modes can cause localized magnetic-field deformation over a finite toroidal range, resulting in pronounced toroidal modulation of plasma--wall interactions.\cite{ref16} These findings indicate that dominant-mode dominance, secondary-mode growth, and intermode phase coupling accompany changes in magnetic-island cross-sectional morphology and may be associated with toroidally nonuniform distributions of three-dimensional magnetic-flux structures, stochastic layers, and structures of strong finite-length separation. A single toroidal section or a single diagnostic alone is therefore often insufficient to fully characterize the complex three-dimensional magnetic topology in RFP plasmas.

Various field-line diagnostics have been developed to investigate complex magnetic topology. Poincaré plots provide a classical and intuitive diagnostic of magnetic topology, but they are not well suited for efficient quantitative classification of regular and chaotic trajectories. Connection length is useful for identifying open field lines, wall connectivity, and edge-loss channels. It has been used in RFX/RFX-mod to analyze particle-loss distributions associated with SHAx boundaries, high-$n$ mode locking, and magnetic reconnection events.\cite{ref15,ref16,ref17} However, it primarily measures the distance traveled by a field line before reaching the boundary and has limited ability to distinguish closed or nearly closed trajectories that remain confined to the core after long distance. Chaos indicators, such as the maximum Lyapunov exponent, the fast Lyapunov indicator, and the Smaller Alignment Index (SALI), can distinguish regular from chaotic trajectories.\cite{ref18} However, these methods generally rely on deviation vectors, variational equations, or tangent information from the field-line mapping, which bears the computational and numerical burden of scanning large sets of initial points in interpolated three-dimensional simulation fields.\cite{ref10,ref18} Lagrangian coherent structures (LCS) can reveal structures of strong finite-length separation in ensembles of neighboring field lines, providing information distinct from single-trajectory geometry or chaos classification.\cite{ref19,ref20,ref21} LCS calculations require the gradient of the flow map or field-line map. Independent calculations on multiple toroidal sections require repeated high-resolution field-line tracing and mapping-gradient calculations, incurring substantial computational cost.\cite{ref19,ref22}

Similar computational constraints have also been examined in studies of LCS in three-dimensional fluid flows. Sulman \textit{et al.} constructed approximate LCS surfaces in three-dimensional flows using a finite number of two-dimensional surfaces and reduced Cauchy--Green tensors; Li \textit{et al.} obtained three-dimensional LCS by detecting and connecting ridge points of the finite-time Lyapunov exponent (FTLE) on sections at different azimuthal positions. Nelson and Jacobs extended the discontinuous-Galerkin finite-time Lyapunov exponent (DG-FTLE) method to complex three-dimensional flow fields.\cite{ref23,ref24,ref25} These studies suggest a feasible approach to reducing the cost of three-dimensional LCS diagnostics: reusing existing trajectory or mapping information\cite{ref26} and reconstructing three-dimensional FTLE ridge surfaces through structural continuity between sections. For complex magnetic fields with strong magnetic shear, multimode coupling, and pronounced toroidal nonuniformity, however, the efficient reconstruction of three-dimensional candidate LCS surfaces from multiple toroidal sections has yet to be demonstrated.

This study combines the weighted Birkhoff average (WBA), two Lagrangian-descriptor-like (LD-like) diagnostics, and FTLE/LCS within a common field-line tracing framework to analyze RFP magnetic topologies of varying complexity from the perspectives of trajectory regularity, local helicity redistribution, and neighboring field-line separation. A multisection FTLE/LCS reconstruction method based on a structured grid and the chain rule for mappings is then proposed. By reusing existing field-line mapping information, this method produces FTLE fields on multiple toroidal sections, and screening criteria are established to determine its range of validity.

The remainder of this paper is organized as follows. Section~\ref{sec:2} introduces the field-line tracing framework, the three diagnostic methods, and the NIMROD simulation results. Section~\ref{sec:3} discusses the joint diagnostics of the evolution from the double-helical-axis (DAx) state to the SHAx state. Section~\ref{sec:4} presents and validates the method for reconstructing three-dimensional LCS surfaces and compares the three-dimensional structures of the three diagnostic quantities. Section~\ref{sec:5} discusses the physical implications and limitations of the joint diagnostics, three-dimensional magnetic topology, and candidate LCS reconstruction, and summarizes the main conclusions.

\section{Field-line tracing framework, topology diagnostics, and simulation data}\label{sec:2}

\subsection{Common field-line tracing framework and Poincaré map}\label{sec:2.1}

The Poincaré, WBA, LD, and FTLE/LCS diagnostics used in this study share a common field-line tracing framework. Both the nonlinear plasma evolution and the subsequent field-line tracing are performed using the NIMROD code.\cite{ref41} At a selected physical time $t=t_k$, the three-dimensional magnetic field is extracted from the nonlinear simulation:

\begin{equation}
\mathbf{B}(R,Z,\phi;t_k)
=
B_R\mathbf{e}_R
+
B_\phi\mathbf{e}_\phi
+
B_Z\mathbf{e}_Z.
\label{eq:1}
\end{equation}

For an initial position $\mathbf{x}_0=(R_{\mathrm{ini}},Z_{\mathrm{ini}},\phi_0)$, the field-line trajectory is determined by the local magnetic-field direction:

\begin{equation}
\frac{\mathrm{d}\mathbf{x}}{\mathrm{d}\ell}
=
\frac{\mathbf{B}(\mathbf{x};t_k)}
{|\mathbf{B}(\mathbf{x};t_k)|},
\qquad
\mathbf{x}(0)=\mathbf{x}_0.
\label{eq:2}
\end{equation}

Here, $\ell$ is the field-line arc length, and $\mathbf{x}_0$ is the initial position. At a fixed physical time, the variation of $(R,Z)$ with $\phi$ can be regarded as a trajectory of a two-dimensional nonautonomous dynamical system in which $\phi$ serves as a time-like parameter.\cite{ref11,ref27} Because the magnetic field satisfies $\nabla\cdot\mathbf{B}=0$, this system has a variety of Hamiltonian phase-space structures, including regular trajectories, resonant magnetic islands, separatrices, and chaotic trajectories.

In these calculations, the initial field-line positions are set to uniformly spread on a rectangular grid on the $\phi=\phi_0$ section. The computational domain, $r\in[0,0.3]$, remains inward of the magnetic-field reversal surface. Here, $r$ is the minor radius of the poloidal plane. The toroidal magnetic-field component $B_\phi$ therefore remains of one sign within this region. The initial grid contains $2700\times3600$ points, and each field line is traced for $N_{\mathrm{tor}}=50$ toroidal periods. Consistent integration parameters, initial-point distributions, and coordinate ranges on the sections are used at various physical times and on different toroidal sections to ensure comparability among the magnetic-topology diagnostics. The coordinates $(r,\theta)$ are used primarily for initial-point parameterization and visualization; calculations involving physical distances between field lines, mapping gradients, and finite stretching rates are all performed in orthogonal physical coordinates on a fixed toroidal section, denoted by $\mathbf{x}_\perp=(X,Y)^{\mathrm T}$.

\subsection{WBA: identification of regular and irregular field-line trajectories}\label{sec:2.2}

The weighted Birkhoff average (WBA) classifies regular and chaotic field-line trajectories by examining the convergence of weighted averages of observables along finite-length trajectories.\cite{ref28} Compared with the ordinary Birkhoff average, WBA introduces smoothly decaying weights near the beginning and end of a trajectory to reduce endpoint effects on the average over a finite integration interval. For smooth quasi-periodic trajectories, WBA typically converges faster than an ordinary time-like average.\cite{ref29,ref43,ref44} For chaotic trajectories, finite-length averages generally converge more slowly because sampling along these trajectories lacks the smooth structure found in quasi-periodic trajectories.\cite{ref30,ref31}

For a discrete field-line trajectory $\{\mathbf{x}_k\}_{k=0}^{N-1}$ starting from the initial point $\mathbf{x}_0$, the weighted Birkhoff average of an observable $f$ is defined as

\begin{equation}
\mathrm{WB}_{N}[f](\mathbf{x}_0)
=
\frac{
\displaystyle
\sum_{k=0}^{N-1}
w\left(\frac{k}{N}\right)
f(\mathbf{x}_k)
}{
\displaystyle
\sum_{k=0}^{N-1}
w\left(\frac{k}{N}\right)
}.
\label{eq:3}
\end{equation}

\noindent Here, $k$ indexes the samples along the field-line trajectory, $f(\mathbf{x}_k)$ is the observable at the $k$th sampling point, and $w(t)$ is a smooth, compactly supported weight function defined on the normalized interval $t\in[0,1]$. We use the weight function adopted in Ref.\cite{ref31} This function and all its derivatives approach zero at both endpoints, suppressing endpoint errors caused by finite-trajectory truncation and improving the convergence rate of averages along regular quasi-periodic trajectories. We use the local poloidal-angle density of the field line relative to the geometric axis as the observable, $f(\mathbf{x}_k)=h_k=\big[\Delta\theta_k/(2\pi)\big]/\Delta N_\phi$, where $\Delta\theta_k$ is the wrapped poloidal-angle increment between adjacent sampling points and $\Delta N_\phi$ is the corresponding toroidal advance in turns. The first and second trajectory intervals each contain $T$ consecutive samples, for a total of $2T$ samples. The residual between the averages over the two intervals can be written as

\begin{equation}
\varepsilon_T(\mathbf{x}_0)
=
\left|
\mathrm{WB}_{T}^{(1)}[f](\mathbf{x}_0)
-
\mathrm{WB}_{T}^{(2)}[f](\mathbf{x}_0)
\right|.
\label{eq:4}
\end{equation}

\noindent The indicator $\mathrm{dig}_T$ is then used to characterize the finite-length convergence accuracy of WBA:\cite{ref31}

\begin{equation}
\mathrm{dig}_T(\mathbf{x}_0)
=
-\log_{10}
\varepsilon_T(\mathbf{x}_0).
\label{eq:5}
\end{equation}

\noindent A larger $\mathrm{dig}_T$ indicates closer agreement between the weighted averages over the first and second trajectory intervals, corresponding to faster convergence of the finite-length trajectory average. Regular quasiperiodic trajectories generally have higher $\mathrm{dig}_T$ values, whereas chaotic trajectories generally have lower $\mathrm{dig}_T$ values. The empirical threshold used in Ref.\cite{ref31} is adopted as a practical classification criterion: trajectories with $\mathrm{dig}_T>5$ are classified as regular, while those with $\mathrm{dig}_T<5$ are classified as irregular or chaotic. Computing $\mathrm{dig}_T$ at each initial point on a section yields a two-dimensional distribution of regular and irregular field-line trajectories.

\subsection{\texorpdfstring{Lagrangian field-line diagnostics: $\mathrm{LD}_{\mathrm{winding}}$ and $\mathrm{LD}_{\mathrm{FLH}}$}{Lagrangian field-line diagnostics: LD (winding) and LD (FLH)}}\label{sec:2.3}

Following the basic concept of a Lagrangian descriptor (LD),\cite{ref22} we can write a class of generalized finite-length Lagrangian trajectory diagnostics for a field-line trajectory $\mathbf{x}=\mathbf{x}(\ell;\mathbf{x}_0)$ starting from $\mathbf{x}_0$ as

\begin{equation}
\mathcal{D}_g(\mathbf{x}_0;L)
=
\int_0^L
g\left[
\mathbf{x}(\ell;\mathbf{x}_0)
\right]
\,\mathrm{d}\ell.
\label{eq:6}
\end{equation}

\noindent Here, $L$ is the field-line integration length, and $g$ is a geometrical or physical quantity evaluated along the trajectory. When $\mathcal{D}_g$ values for different initial points are mapped back onto the initial section, field lines with similar finite-length trajectory histories may form relatively smooth or uniform regions, whereas pronounced gradients or nonsmooth structures may emerge between different types of field-line populations. This study uses two trajectory-dependent LD-like field-line diagnostics: $\mathrm{LD}_{\mathrm{winding}}$ and $\mathrm{LD}_{\mathrm{FLH}}$. Both belong to the broader class of Lagrangian trajectory-based field-line diagnostics.

\subsubsection{\texorpdfstring{$\mathrm{LD}_{\mathrm{winding}}$: finite-length field-line winding}{LD (winding): finite-length field-line winding}}\label{sec:2.3.1}

Field lines on a magnetic surface wind in both toroidal and poloidal directions. Experimental field-line mapping in W7-X demonstrates that rotational transform can describe the average poloidal advance of a field line on a magnetic surface and relate rational winding locations to resonant island chains.\cite{ref32} For a rational rotational transform $\iota=n/m$, a field line can form a periodic orbit after a finite number of toroidal periods and produce an island chain associated with the corresponding $(m,n)$ resonance on a Poincaré section.

Let $\theta_{\mathrm{u}}$ denote the continuously unwrapped poloidal angle along a field line and $\phi$ the toroidal angle. We therefore define the finite-length field-line winding diagnostic $\mathrm{LD}_{\mathrm{winding}}$ as the finite-length average along a field line starting from the section $\phi=\phi_0$

\begin{equation}
\mathrm{LD}_{\mathrm{winding}}
(\mathbf{x}_0;\Delta\phi)
=
\frac{1}{\Delta\phi}
\int_{\phi_0}^{\phi_0+\Delta\phi}
\frac{\mathrm{d}\theta_{\mathrm{u}}}{\mathrm{d}\phi}
\,\mathrm{d}\phi.
\label{eq:7}
\end{equation}

\noindent When $\Delta\phi=2\pi N_{\mathrm{tor}}$, where $N_{\mathrm{tor}}$ is the number of toroidal turns traced, $\mathrm{LD}_{\mathrm{winding}}$ represents the average number of poloidal turns per toroidal turn, i.e., the finite-length rotational transform. For a regular magnetic island dominated by a single helical mode, field lines can maintain a stable average winding relationship over a finite length, potentially producing a relatively uniform $\mathrm{LD}_{\mathrm{winding}}$ plateau inside the island. For an ideal resonant trajectory satisfying $m\theta-n\phi=\mathrm{const.}$, $\mathrm{d}\theta/\mathrm{d}\phi=n/m$. In chaotic or complex trajectory regions, field lines can migrate between different local resonances and magnetic-topology regions. Their finite-length winding rates may vary with the initial conditions and integration length, causing $\mathrm{LD}_{\mathrm{winding}}$ to exhibit nonuniformity, fine-scale fragmentation, or strong gradients. Based on these features, this diagnostic is used to identify regular flux tubes and magnetic-island regions with similar winding properties, distinguish local populations of regular field lines associated with dominant or secondary modes, and compare spatial partitions at different physical times and toroidal sections.

\subsubsection{\texorpdfstring{$\mathrm{LD}_{\mathrm{FLH}}$: field-line helicity in the Coulomb gauge}{LD (FLH): field-line helicity in the Coulomb gauge}}\label{sec:2.3.2}

The volume-integral definition of magnetic helicity is

\begin{equation}
H
=
\int_V
\mathbf{A}\cdot\mathbf{B}
\,\mathrm{d}V.
\label{eq:8}
\end{equation}

\noindent Here, $\mathbf{A}$ is the magnetic vector potential satisfying $\nabla\times\mathbf{A}=\mathbf{B}$, and the integral is over volume $V$. Total magnetic helicity is a global topological quantity describing the winding, twisting, and linkage of magnetic flux tubes. However, the scalar $H$ does not directly provide the spatial distribution of helicity among different magnetic-flux regions. Field-line helicity (FLH) assigns helicity-related information to individual field lines or local flux tubes by integrating $\mathbf{A}\cdot\mathrm{d}\mathbf{l}$ along a single field line.\cite{ref33,ref34,ref35,ref36} This localized representation still depends on the gauge of the vector potential and cannot be regarded as a gauge-independent local helicity density. In this study, its spatial partitioning, relative uniformity, gradients, and relative changes are compared using a common Coulomb gauge and the same computational procedure.\cite{ref37} The vector potential in the Coulomb gauge, $\mathbf{A}_{\mathrm{C}}$, satisfies

\begin{equation}
\nabla\times\mathbf{A}_{\mathrm{C}}=\mathbf{B},
\qquad
\nabla\cdot\mathbf{A}_{\mathrm{C}}=0.
\label{eq:9}
\end{equation}

For a field-line segment $\gamma(\mathbf{x}_0;L)$ starting from $\mathbf{x}_0$ and integrated over a length $L$, the FLH diagnostic $\mathrm{LD}_{\mathrm{FLH}}$ is defined as 

\begin{equation}
\mathrm{LD}_{\mathrm{FLH}}
(\mathbf{x}_0;L)
=
\int_0^L
\mathbf{A}_{\mathrm{C}}
\left[
\mathbf{x}(\ell;\mathbf{x}_0)
\right]
\cdot
\frac{
\mathbf{B}
\left[
\mathbf{x}(\ell;\mathbf{x}_0)
\right]
}{
\left|
\mathbf{B}
\left[
\mathbf{x}(\ell;\mathbf{x}_0)
\right]
\right|
}
\,\mathrm{d}\ell.
\label{eq:10}
\end{equation}

\noindent Residual gauge freedom remains in the Coulomb gauge. We therefore use toroidally periodic boundary conditions and a perfectly conducting radial wall in the periodic cylindrical computational domain, together with fixed, consistent boundary constraints and a numerical solution procedure for the Coulomb-gauge vector potential. All FLH values are calculated using the same gauge and boundary conventions. Accordingly, we compare their spatial distributions, gradients, relative uniformity, and relative changes, rather than gauge-independent absolute local helicity. Under the corresponding field-line mapping, boundary conditions, and gauge conventions, total magnetic helicity can be expressed as a magnetic-flux-weighted integral of field-line helicity over the initial section:

\begin{equation}
H
=
\int_{\Sigma_0}
\mathrm{LD}_{\mathrm{FLH}}(\mathbf{x}_0)
B_n(\mathbf{x}_0)
\,\mathrm{d}S.
\label{eq:11}
\end{equation}

\noindent Here, $B_n$ is the component of the magnetic field normal to the initial section. Previous studies show that FLH can distinguish complex magnetic fields with similar total magnetic helicities but different local connectivity. During localized magnetic reconnection, total magnetic helicity may change only slightly, while FLH can undergo organized redistribution among different field-line populations, thereby characterizing local topological changes that are difficult to resolve from the global helicity integral.\cite{ref34} In studies of coronal magnetic fields, FLH has been used to describe nonuniform helicity distributions among different magnetic-flux regions and regions where helicity is concentrated and associated with twisted flux ropes.\cite{ref35} Specific magnetic-relaxation simulations also show that complex initial magnetic fields can form relatively independent flux tubes through reconnection and self-organization, with the FLH distribution within the final flux tubes becoming more uniform.\cite{ref38} If field lines within the same regular flux tube have similar connectivity and helicity histories, their $\mathrm{LD}_{\mathrm{FLH}}$ values may form a relatively uniform plateau; complex regions with different trajectory histories may exhibit stronger gradients and more intricate spatial distributions.

\subsection{FTLE and LCS calculation}\label{sec:2.4}

The finite-time Lyapunov exponent (FTLE) measures the maximum separation of neighboring field-line trajectories over a finite field-line integration length. For a field-line starting point on the initial section $\Sigma_0$, $(r_0,\theta_0)$ can be used to label its position, while the physical coordinates used in deformation calculations are denoted as $\mathbf{x}_0=(X_0,Y_0)^{\mathrm T}$. The finite-length field-line mapping is defined as

\begin{equation}
\boldsymbol{\Phi}_0^T:
\mathbf{x}_0
\mapsto
\mathbf{x}(T;\mathbf{x}_0).
\label{eq:12}
\end{equation}

\noindent Here, $\mathbf{x}_0$ is the initial field-line position on the starting section, and $\mathbf{x}(T;\mathbf{x}_0)$ is the endpoint of the same field line after integration over a finite length. In this study, the endpoint corresponds to the field-line position on the final section after the same number of toroidal turns. The mapping describes the spatial deformation, over a finite arc length, of the field-line ensemble released from the initial section. The quantity $D\boldsymbol{\Phi}_0^T$ is the Jacobian of the finite-length field-line mapping. The right Cauchy--Green strain tensor is then constructed as

\begin{equation}
\mathbf{C}_0^T
=
\left(D\boldsymbol{\Phi}_0^T\right)^{\mathrm{T}}
D\boldsymbol{\Phi}_0^T.
\label{eq:13}
\end{equation}

\noindent The FTLE is defined using the largest eigenvalue $\lambda_{\max}$ of this tensor:

\begin{equation}
\sigma_T(\mathbf{x}_0)
=
\frac{1}{|T|}
\ln\sqrt{\lambda_{\max}
\left[\mathbf{C}_0^T(\mathbf{x}_0)\right]}.
\label{eq:14}
\end{equation}

\noindent Here, the field-line map connects sections separated by a prescribed number of toroidal turns. The FTLE is normalized by the actual arc length of each field-line segment.

A larger $\sigma_T$ indicates stronger local maximum stretching and separation of neighboring field lines over the prescribed integration length, whereas a smaller $\sigma_T$ corresponds to weaker field-line stretching. The mapping Jacobian is computed by finite differencing the endpoints of field lines traced from neighboring initial points.\cite{ref11} Continuous and pronounced high-value ridges in the FTLE field are considered as candidate Lagrangian coherent structures (LCS).\cite{ref39} These ridges correspond to regions of strong local separation over finite field-line lengths and can help identify the peripheries of dominant and secondary magnetic islands, interfaces between regular and chaotic regions, and finite-length dynamical partitions within chaotic regions. High-value FTLE ridges are used here as indicators of candidate LCS; LCS in the strict variational sense must satisfy additional conditions involving the eigenvalues and eigenvectors of the Cauchy--Green tensor and the normal stretching rate.\cite{ref11,ref19,ref40}

\subsection{NIMROD data source, simulation setup, and representative stages}\label{sec:2.5}

\subsubsection{Numerical configuration and magnetic-field output}\label{sec:2.5.1}

The evolution of the RFP plasma is simulated using the three-dimensional nonlinear single-fluid magnetohydrodynamic (MHD) model in NIMROD.\cite{ref41} A periodic cylindrical geometry based on KTX parameters is adopted (Fig. 1). The plasma minor radius is $a=0.38\ \mathrm{m}$, and the equivalent major radius is $R_0=1.40\ \mathrm{m}$.\cite{ref42} For the initial RFP equilibrium, the safety factor $q(r)=rB_z/(R_0B_\theta)$ is specified as
$q(r)=(0.62a/R_0)[1-2.011(r/a)^2+1.057(r/a)^4]$. The reference Alfvén speed is defined as $V_A=B_0/\sqrt{\mu_0\rho_0}$, where $B_0$ is the magnetic-field strength on the magnetic axis of the initial equilibrium, and $\rho_0$ is the uniform initial mass density. The corresponding Alfvén time is $\tau_A=a/V_A$. The reference Lundquist and Reynolds numbers are defined as $S_0=aV_A/D_\eta$ and $\mathrm{Re}_0=aV_A/\nu$, respectively, where $D_\eta$ and $\nu$ denote the magnetic diffusivity and kinematic viscosity. The magnetic Prandtl number is $P_m=\nu/D_\eta=1$. An anisotropic heat-transport model is used for the pressure/temperature evolution, with the ratio of parallel to perpendicular thermal diffusivities set to $10^6$.

\begin{figure*}[!htbp]
\centering
\includegraphics[width=150mm,height=110mm,keepaspectratio]{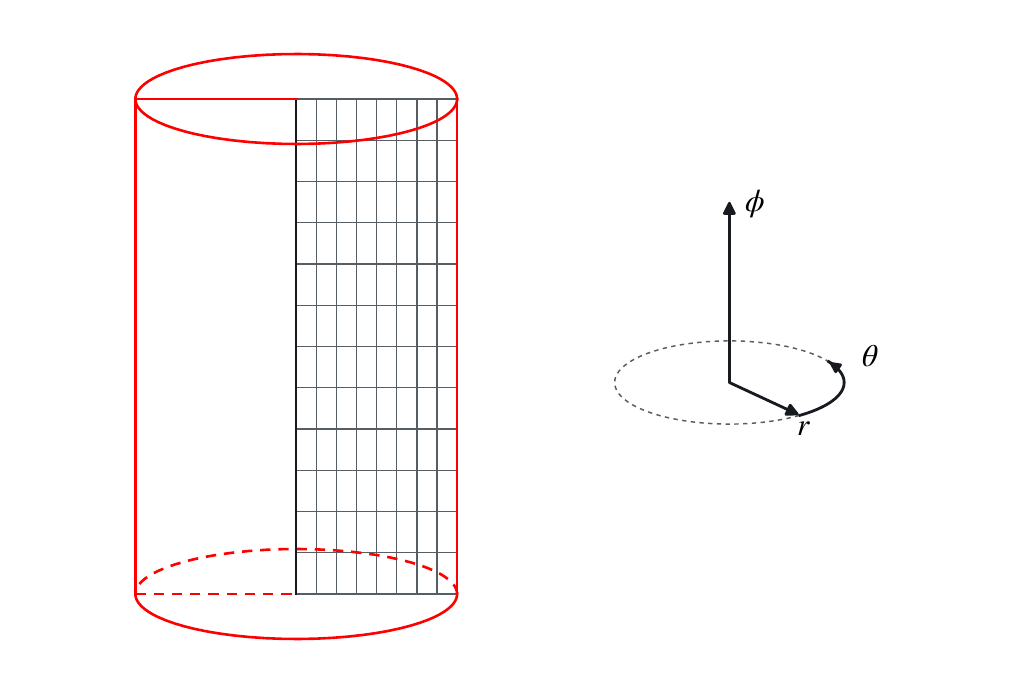}
\caption{Schematic of the periodic cylindrical geometry and rectangular finite-element mesh used in the NIMROD simulation. Fields are periodic in the poloidal $\theta$ and toroidal $\phi$ directions.}
\label{fig:1}
\end{figure*}
\FloatBarrier

\subsubsection{Global nonlinear evolution and selection of representative stages}\label{sec:2.5.2}

\begin{figure*}[p]
\centering
\includegraphics[width=\MainFigureWidth,height=180mm,keepaspectratio]{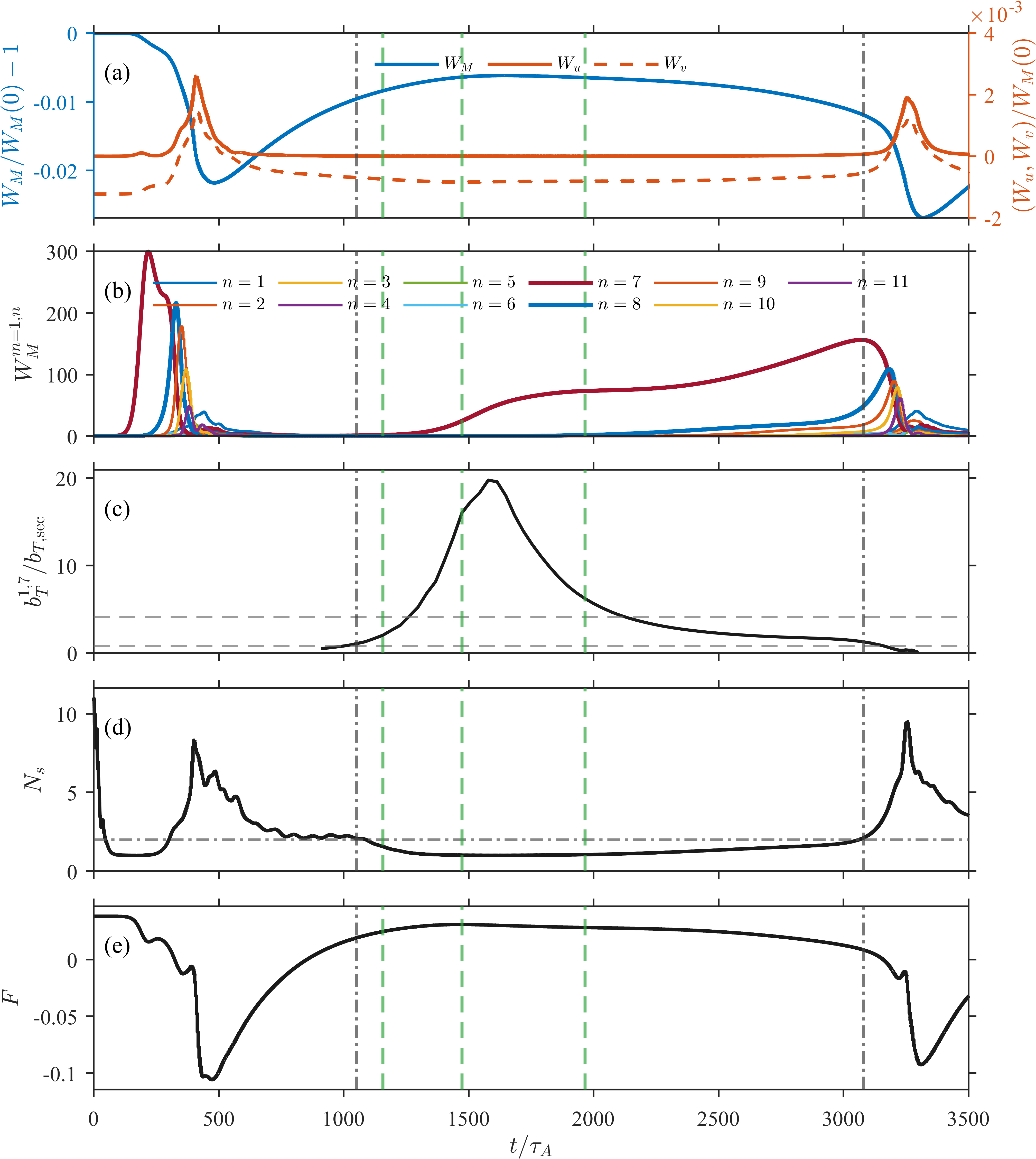}
\caption{Global evolution of the simulated RFP plasma. (a) Magnetic-energy change $W_M/W_M(0)-1$ (blue, left axis), mean-subtracted internal energy (solid orange), and kinetic energy (dashed orange), with both orange traces normalized to $W_M(0)$. (b) Magnetic energies of the $m=1$, $n=1$--$11$ modes. (c) Ratio of the dominant $(1,7)$ mode amplitude to the root-sum-square of the $m=1$ secondary-mode amplitudes ($n=1$--$10$, $n\ne7$), computed from the boundary toroidal magnetic field. (d) The spectral spread $N_s$. (e) Reversal parameter $F$. Gray vertical dash-dotted lines delimit the QSH interval; green dashed lines mark the DAx, SHAx1, and SHAx2 snapshots at $t/\tau_A=1156.7$, $1473.2$, and $1965.4$, respectively. Horizontal guides indicate amplitude ratios of $0.8$ and $4.1$ in (c) and $N_s=2$ in (d).}
\label{fig:2}
\end{figure*}

Figure~\ref{fig:2} shows a complete QSH evolution cycle, with time normalized to the Alfvén time $\tau_A$ on the horizontal axis. Based on the spectral spread $N_s$, defined as $N_s=\left[\sum_n\left(W_M^{1,n}/\sum_{n^{\prime}}W_M^{1,n^{\prime}}\right)^2\right]^{-1}$ (where $W_M^{1,n}$ is the magnetic perturbation energy of the $(m,n)=(1,n)$ mode) and shown in Fig.~\ref{fig:2}(d), the interval $t/\tau_A\simeq1050$--$3075$, between the two gray dashed lines, corresponds to the QSH cycle analyzed in this study. During this interval, the $m/n=1/7$ component gradually becomes dominant, and the system transitions from a double-axis QSH state to a single-axis QSH state near $t/\tau_A\simeq1250$. Figure~\ref{fig:2}(c) shows the ratio of the dominant $(1,7)$ mode amplitude to the combined secondary-mode amplitude, $b_T^{1,7}/b_{T,\mathrm{sec}}$. Here, $b_T^{1,n}$ is the amplitude of the $(m,n)=(1,n)$ mode in the boundary toroidal magnetic field, and $b_{T,\mathrm{sec}}=\big[\sum_{n=1,\,n\ne7}^{10}(b_T^{1,n})^2\big]^{1/2}$ is the root-sum-square amplitude of the $m=1$ secondary modes with $n=1$--$10$. The ratio peaks near $t/\tau_A\simeq1600$ and subsequently decreases as the secondary modes become relatively stronger. During the evolution of the total magnetic energy, the spectral spread $N_s$, and the reversal parameter $F$, the following three times are selected to represent the three typical magnetic topologies analyzed below, based on the dominant-mode amplitude, its amplitude relative to the secondary modes, the spectral spread, and the underlying Poincaré structures:

\begin{itemize}
\item DAx state: $t=1156.7\tau_A$;
\item Early SHAx1 state: $t=1473.2\tau_A$;
\item Intermediate SHAx2 state during secondary-mode growth: $t=1965.4\tau_A$.
\end{itemize}

At $t=1156.7\tau_A$, the dominant $m/n=1/7$ mode is already established, but its amplitude differs only moderately from those of the other $m=1$ components. The Poincaré section retains a double-helical-axis or dual-core structure, corresponding to the DAx state. At $t=1473.2\tau_A$, the dominant mode becomes substantially more prominent and the spectrum more strongly concentrated in that mode, with the field lines organized mainly around a single helical core. This is the early SHAx state, hereafter denoted as SHAx1. At $t=1965.4\tau_A$, the $m/n=1/7$ mode remains dominant, but secondary components such as $m/n=1/8$ become relatively stronger, accompanied by local secondary islands and increasingly complex structures around the dominant island. This stage is hereafter denoted as SHAx2.

\subsubsection{Basic Poincaré characterization}\label{sec:2.5.3}

\begin{figure*}[tp]
\centering
\includegraphics[width=\MainFigureWidth,height=180mm,keepaspectratio]{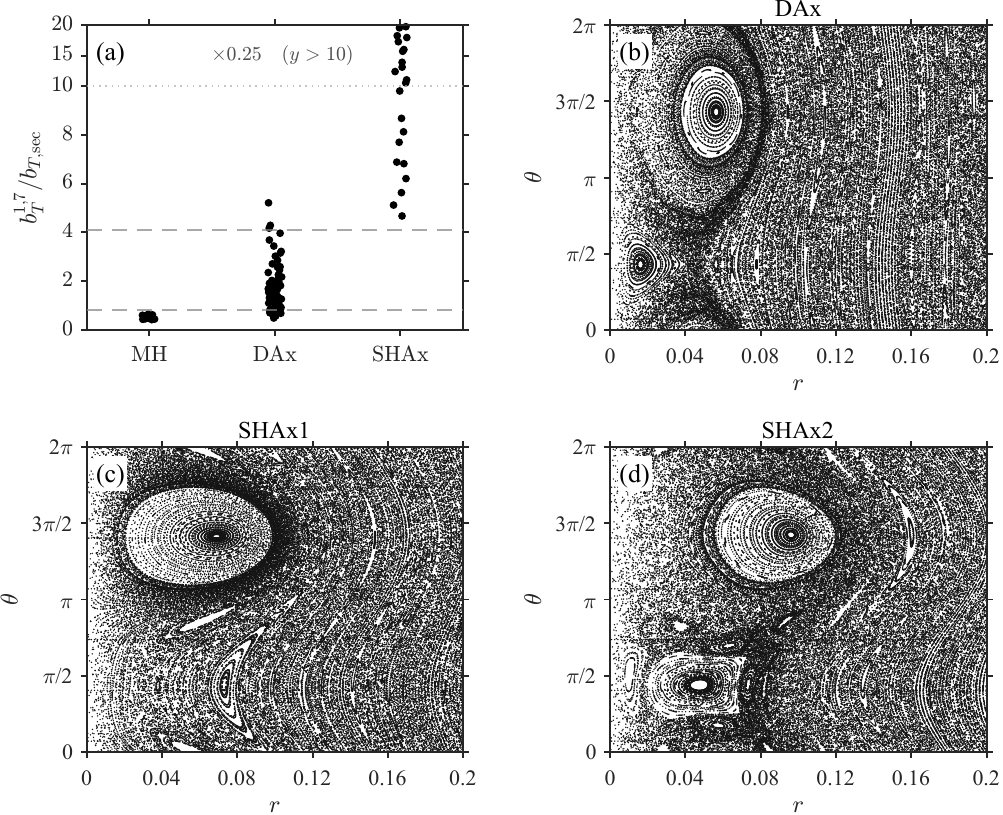}
\caption{Mode-amplitude ratios and representative magnetic topologies. (a) Dominant-to-combined-secondary amplitude ratios for the MH, DAx, and SHAx states. Gray dashed lines mark empirical reference levels of $0.8$ and $4.1$. The vertical scale above $10$ is compressed by a factor of $0.25$, while tick labels retain the original values. (b)--(d) Poincaré sections at $\phi=0$ for the DAx, SHAx1, and SHAx2 snapshots, respectively, selected in Fig.~\ref{fig:2}.}
\label{fig:3}
\end{figure*}

Figure~\ref{fig:3}(a) shows the amplitude ratio $b_T^{1,7}/b_{T,\mathrm{sec}}$ for the MH, DAx, and SHAx states. Each point corresponds to a time instant within the same sawtooth cycle, with the states classified according to the magnetic topology shown in the Poincaré plots. The amplitude ratio increases successively from MH through DAx to SHAx, reflecting the evolution of the magnetic spectrum from multimode competition to dominance by a single mode, with slight overlap between the distributions of adjacent states. The dashed lines at 0.8 and 4.1 provide approximate reference levels for comparison with the present results. These values were selected based on the amplitude-ratio distributions of the three magnetic-topology states in the RFX-mod experiments shown in Fig.~3(f) of Lorenzini \textit{et al.}\cite{ref7} Figure~\ref{fig:3}(b) shows the double-axis QSH state, including the dominant magnetic island, the flux-tube structures corresponding to the two original O-points, and some of the chaotic region between them. Figure~\ref{fig:3}(c) shows the single-axis QSH state, SHAx1, characterized mainly by a single off-axis helical core and a relatively continuous region of regular trajectories within it. The magnetic island is large, while secondary islands and complex point distributions remain around its periphery. Figure~\ref{fig:3}(d) shows the single-axis QSH state, SHAx2, in which the dominant island, a secondary island of comparable size, and an extensive chaotic region between them coexist, even though the corresponding secondary-mode amplitude remains much smaller than that of the dominant mode.

\section{Joint WBA--LD--LCS diagnostics of DAx--SHAx evolution}\label{sec:3}

This section compares the topological states at the three selected times using WBA, $\mathrm{LD}_{\mathrm{winding}}$, $\mathrm{LD}_{\mathrm{FLH}}$, and FTLE/LCS. The analysis focuses on the spatial correspondence among the dominant and secondary regular magnetic-flux regions and the surrounding irregular structures identified by the different diagnostics, and on changes in topological morphology between toroidal sections.

\subsection{WBA signatures of regular and irregular field-line regions}\label{sec:3.1}

\begin{figure*}[tp]
\centering
\includegraphics[width=\MainFigureWidth,height=180mm,keepaspectratio]{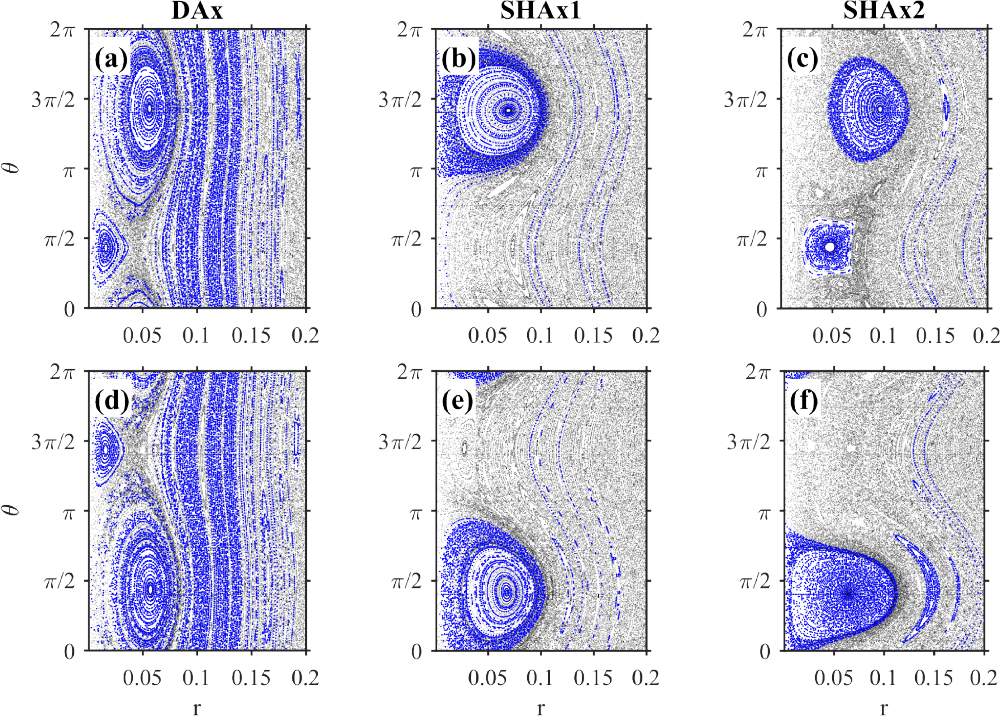}
\caption{WBA identification of regular field-line regions on two toroidal sections. Columns correspond to the DAx, SHAx1, and SHAx2 snapshots in Fig.~\ref{fig:2}. Panels (a)--(c) show $\phi=0$, and (d)--(f) show $\phi=\pi$. Blue points highlight trajectories selected as regular by the WBA criterion $\mathrm{dig}_T>5$, superimposed on the gray Poincaré point distributions.}
\label{fig:4}
\end{figure*}

Figure~\ref{fig:4} shows the regular and irregular field-line regions identified by WBA at the three representative stages. Unlike Poincaré plots, WBA classifies each initial point according to the convergence properties of finite-length trajectory averages, providing a more direct characterization of the spatial partition between regular magnetic-flux regions and irregular field-line regions. As shown in Figs.~\ref{fig:4}(a) and 4(d), the core of the DAx state contains two main regions of regular trajectories on both the $\phi=0$ and $\phi=\pi$ toroidal sections. The larger region corresponds to the dominant $m/n=1/7$ helical magnetic island, while the smaller region consists of the central magnetic-flux trajectories surrounding the original axis. As the dominant $m/n=1/7$ mode strengthens, the central regular magnetic-flux region gradually shrinks and becomes indistinguishable at later stages, when the magnetic topology transitions to the SHAx state, as shown in Figs.~\ref{fig:4}(b) and 4(e). At this stage, only the regular trajectories of the dominant island remain in the inner core, while the outer regular trajectories disappear. The shapes and sizes of the regular-trajectory regions generally correspond well between the two toroidal positions. As secondary modes, including particularly the $m/n=1/8$ mode, grow, another regular-trajectory region emerges in addition to the dominant island. When the dominant and secondary modes coexist, the geometries of the two regular-trajectory regions differ markedly between the two toroidal positions. On the $\phi=0$ section [Fig.~\ref{fig:4}(c)], the two regions lie at different poloidal positions, and both are approximately elliptical in shape. On the $\phi=\pi$ section [Fig.~\ref{fig:4}(f)], they lie at the same poloidal position, while the $m/n=1/8$ secondary trajectories are located farther outward radially and have a more crescent-like shape. This toroidal variation accompanies the increasing complexity of local magnetic topology and changes in the three-dimensional magnetic-field morphology during the secondary-mode growth.

The results at these times and toroidal positions show that dominant-mode dominance does not imply that the entire SHAx magnetic field consists of regular magnetic surfaces. Even when a relatively intact regular magnetic-flux region exists within the main helical core, extensive irregular field-line regions may surround it, and local regular magnetic islands may emerge and persist near secondary resonances. Figure~\ref{fig:4} compares only two toroidal sections separated by $\pi$. Thus, the ``toroidal nonuniformity'' discussed here refers primarily to those directly observable morphological differences between sections, rather than to a complete quantitative characterization of nonuniformity over the entire toroidal direction. The subsequent $\mathrm{LD}_{\mathrm{winding}}$ results on multiple toroidal sections will further examine this toroidal variation. Together with $\mathrm{LD}_{\mathrm{FLH}}$ and LCS, these results will be used to analyze the internal structures of regular regions and their finite-length boundaries.

\subsection{\texorpdfstring{$\mathrm{LD}_{\mathrm{winding}}$ and $\mathrm{LD}_{\mathrm{FLH}}$ signatures}{LD (winding) and LD (FLH) signatures}}\label{sec:3.2}

Building on the regular--irregular trajectory partition identified by WBA in Sec.~\ref{sec:3.1}, this section presents the dynamical partitions at the three representative stages from the perspective of quantities accumulated along field lines. $\mathrm{LD}_{\mathrm{winding}}$ describes the average winding of field lines over a finite length, whereas $\mathrm{LD}_{\mathrm{FLH}}$ describes the helicity accumulated along field lines in the Coulomb gauge. Although the two diagnostics have different physical definitions, both exhibit relatively smooth plateaus within regular magnetic-flux regions and pronounced gradients and secondary structures between different field-line populations.

\begin{figure*}[tp]
\centering
\includegraphics[width=\MainFigureWidth,height=180mm,keepaspectratio]{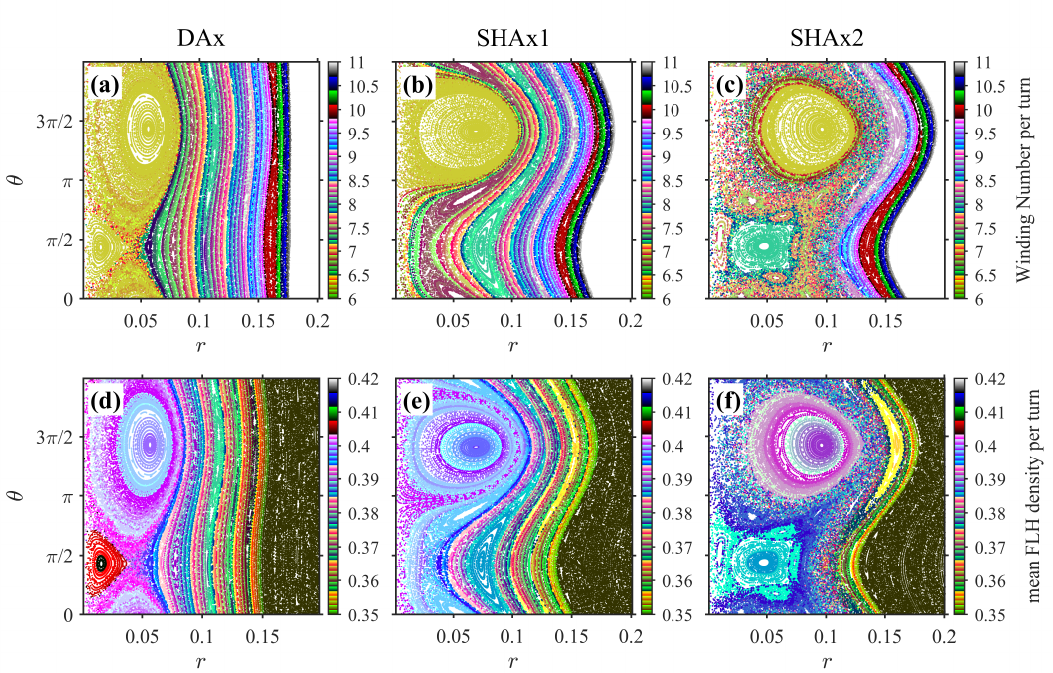}
\caption{Field-line winding and helicity diagnostics at $\phi=0$. Columns correspond to DAx, SHAx1, and SHAx2. (a)--(c) Finite-length winding number per toroidal turn, $\mathrm{LD}_{\mathrm{winding}}$. (d)--(f) Mean FLH per turn evaluated in the common Coulomb gauge. Colors encode the corresponding diagnostic values at the section points. FLH values are gauge dependent and are used here to compare spatial partitions and relative variations.}
\label{fig:5}
\end{figure*}

The $\mathrm{LD}_{\mathrm{winding}}$ distributions in Figs.~\ref{fig:5}(a)--(c) show the average winding of different field-line populations over a finite integration length. Regular or quasiperiodic field-line trajectories within the same flux tube have similar average rotational transforms and therefore form continuous $\mathrm{LD}_{\mathrm{winding}}$ plateaus on the section. By contrast, field lines near island boundaries and in chaotic regions may be influenced by multiple resonant structures. Their finite-length winding numbers are more sensitive to the initial position, resulting in stronger gradients and fragmented spatial distributions. At all three representative times, a continuous plateau with values close to 7 is present within the dominant island, indicating relatively stable and consistent winding within this field-line population, in agreement with the dominant $m/n=1/7$ helical component in the simulation. During the evolution from DAx to SHAx, the plateau gradually forms a single helical core around the yellow dominant-island region with $\mathrm{LD}_{\mathrm{winding}}=7$. Meanwhile, as the $1/8$ secondary mode grows, a crescent-shaped secondary island with $\mathrm{LD}_{\mathrm{winding}}=8$ begins to form near the $1/8$ surface (Fig.~\ref{fig:5}(b)). During the evolution from SHAx1 to SHAx2, the secondary island with $\mathrm{LD}_{\mathrm{winding}}=8$ also develops a helical core (Fig.~\ref{fig:5}(c)). In contrast, the region between the primary and secondary islands no longer exhibits a single stable structure. Instead, it displays a multiscale, nonuniform winding distribution, revealing more complex finite-length dynamics among various resonant field-line populations.

The $\mathrm{LD}_{\mathrm{FLH}}$ distributions in Figs.~\ref{fig:5}(d)--(f) exhibit features similar to those in the winding-number distributions. The diagnostic $\mathrm{LD}_{\mathrm{FLH}}$ is relatively smooth inside regular magnetic islands. Crescent-shaped regions with uniform distributions also occur near other resonant surfaces, whereas magnetically chaotic regions exhibit fragmented spatial distributions. At the DAx and SHAx1 stages, the geometries of the various FLH regions outside the dominant island vary rapidly, whereas FLH variations within them are much weaker. This pattern of relatively uniform interiors and rapid boundary changes is consistent with the tendency toward uniform FLH within discrete flux tubes reported in previous magnetic-relaxation studies.\cite{ref38} This feature is more pronounced at the SHAx2 stage. The dominant island retains a well-defined FLH partition, while the smaller regular island associated with the secondary mode also exhibits an $\mathrm{LD}_{\mathrm{FLH}}$ region distinct from that of the dominant island. This region also corresponds to the winding plateau with $\mathrm{LD}_{\mathrm{winding}}\simeq8$. Between the dominant and secondary islands and outside the regular flux tubes, several $\mathrm{LD}_{\mathrm{FLH}}$ regions that remain distinguishable at the DAx stage are gradually replaced by denser gradients and finer structures as irregular field-line regions expand and the local topology becomes more complex. As noted above, localized reconnection in complex magnetic fields can redistribute field-line helicity locally while causing only small changes in the total magnetic helicity.

Taken together, $\mathrm{LD}_{\mathrm{winding}}$ and $\mathrm{LD}_{\mathrm{FLH}}$ provide complementary information. The former is a geometric quantity that characterizes the average winding of field-line populations and their association with resonant-mode structures. The latter is obtained by integrating the vector potential along field lines and, in the Coulomb gauge, gives the distribution of magnetic helicity among field lines. It can therefore distinguish regions with similar average winding but different helicity values. For example, in the DAx state, the dominant island and the regular region around the original magnetic axis both have winding numbers close to 7 (Fig.~\ref{fig:5}(a)), but they exhibit clearly different $\mathrm{LD}_{\mathrm{FLH}}$ values (Fig.~\ref{fig:5}(d)). Russell \textit{et al.}\cite{ref34} derived an evolution equation for field-line helicity that relates its time variation to the line-integrated parallel electric field and to field-line endpoint terms. Their study further showed that, in the complex magnetic fields they considered, localized reconnection can redistribute field-line helicity while the total magnetic helicity remains approximately conserved. This provides a dynamical basis for using FLH to study helicity redistribution during magnetic reconnection.

\subsection{FTLE/LCS signatures and comparison with LD/WBA}\label{sec:3.3}

\begin{figure*}[tp]
\centering
\includegraphics[width=\MainFigureWidth,height=180mm,keepaspectratio]{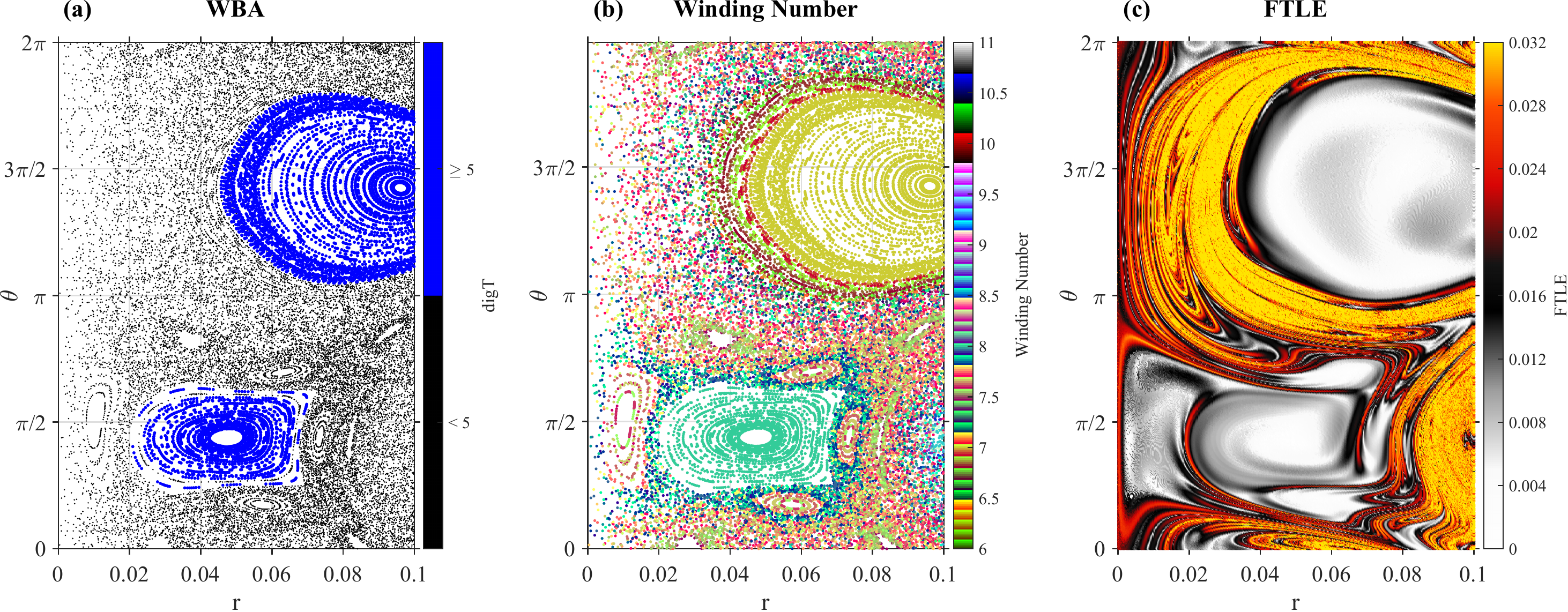}
\caption{Comparison of WBA, winding number, and FTLE in the SHAx2 state at $\phi=0$ over $0\leq r\leq0.1$. (a) WBA classification, with blue and black points denoting $\mathrm{dig}_T\geq5$ and $\mathrm{dig}_T<5$, respectively. (b) Finite-length winding number $\mathrm{LD}_{\mathrm{winding}}$. (c) Arc-length-normalized FTLE, whose pronounced high-value ridges are treated as candidate LCS.}
\label{fig:6}
\end{figure*}

To examine the spatial correspondence between high-value FTLE ridges and the structures identified by WBA, $\mathrm{LD}_{\mathrm{winding}}$, and $\mathrm{LD}_{\mathrm{FLH}}$, we consider the SHAx2 magnetic topology. The topology at this stage is particularly rich: it contains a clearly defined dominant island, a secondary island, and a series of island chains associated with their coupling. The computed FTLE field is shown in Fig.~\ref{fig:6}(c), where the high-value ridges form a spatially organized network. The FTLE is generally low inside the dominant and secondary islands, while stretched, curled, and interwoven high-FTLE bands appear around their peripheries. This result is consistent with the dynamical interpretation of chaotic magnetic fields provided by LCS. In finite-time dynamical systems, pronounced high-value FTLE ridges are often used to identify candidate LCS associated with strong finite-time separation of neighboring trajectories. They describe the locally strongest attracting or repelling structures and can be viewed as finite-interval extensions of infinite-time stable/unstable manifolds.\cite{ref19} For magnetic field lines, Di Giannatale \textit{et al.}\cite{ref11} further showed that such structures can reveal a hidden dynamical skeleton that is difficult to resolve using conventional Poincaré plots and distinguish field-line populations with different finite-length separation and connectivity characteristics.

These boundary features become clearer in comparison with the results of the other two methods. The WBA results in Fig.~\ref{fig:6}(a) show extensive magnetically chaotic regions, while regular trajectories remain in the cores of the dominant and secondary islands. In Fig.~\ref{fig:6}(b), an approximately uniform winding plateau forms inside the dominant island, whereas the secondary island constitutes a separate region with different winding characteristics.
Comparing Fig.~\ref{fig:6}(c) with Figs.~\ref{fig:6}(a) and 6(b) shows that strong FTLE structures generally do not lie within the uniform $\mathrm{LD}_{\mathrm{winding}}$ plateaus, but are distributed mainly along their peripheries and in transition zones between regions with different winding properties. In particular, around the dominant island, at the edges of the secondary island, and in the complex region between them, the irregular trajectories identified by WBA, rapid spatial variations in $\mathrm{LD}_{\mathrm{winding}}$, and high-value FTLE ridges show pronounced spatial correspondence, which reveals three different but complementary dynamical aspects of the same magnetic-topology partition, i.e., the trajectory-average convergence, the single-trajectory accumulated properties, and the finite-length separation of neighboring trajectories.\ When field-line populations with different finite-length winding properties are spatially adjacent and accompanied by large field-line mapping gradients, the corresponding region often also exhibits a strong FTLE response. However, high-FTLE structures do not uniformly fill the entire chaotic region, but form a multiscale network of bands and filaments. This indicates that ``chaos'' does not imply spatially uniform finite-length field-line dynamics. Even within the same chaotic sea, local regions with different separation strengths and organized finite-time dynamical structures may exist, consistent with previous LCS studies that show a hidden dynamical skeleton within chaotic magnetic fields.\cite{ref11}

\section{Chain-rule reconstruction of three-dimensional LCS}\label{sec:4}

\subsection{Chain-rule reconstruction based on a structured material grid}\label{sec:4.1}

The results in Sec.~\ref{sec:3} show that the dominant magnetic island, secondary islands, and their surrounding finite-length separation structures in RFP plasmas all exhibit pronounced three-dimensional features. The computational costs of WBA and LD are low, whereas obtaining a continuous toroidal distribution of LCS using conventional methods requires a new high-resolution initial grid on each toroidal section, followed by independent field-line tracing and FTLE calculation. For the high-resolution grid used here, repeated field-line integration constitutes the main computational cost of three-dimensional LCS reconstruction. To reduce the need for repeated computation, we propose an FTLE/LCS reconstruction framework based on a structured material grid and the chain rule for mapping Jacobians.

\begin{figure*}[tp]
\centering
\includegraphics[width=\MainFigureWidth,height=180mm,keepaspectratio]{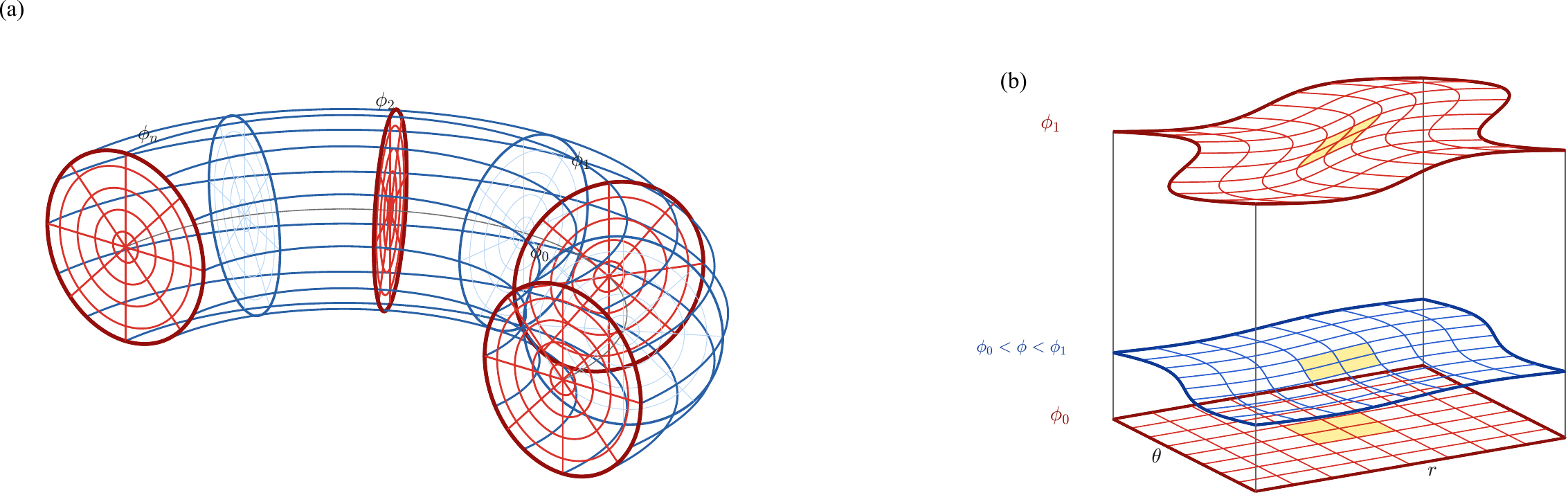}
\caption{Schematic of chain-rule FTLE reconstruction using a structured material grid. (a) Field-line-traced sections (red) and intermediate material-grid sections (light blue) within the outer boundary $r=a_{\max}$ (dark blue). (b) Local correspondence of material cells (yellow) on the initial section $\phi_0$, an intermediate section $\phi_0<\phi<\phi_1$, and the later section $\phi_1$. Fixed material labels and grid connectivity are retained as the section geometry deforms, enabling the mapping Jacobians to be related by the chain rule.}
\label{fig:7}
\end{figure*}

A structured initial grid is defined on the reference section $\phi_0$, and each grid point is assigned a fixed material label $\boldsymbol{\xi}=(\xi_1,\xi_2)^{\mathrm{T}}$. As the material points propagate along their respective field lines, their orthogonal physical coordinates on the section at an arbitrary toroidal position $\phi$ are written as $\mathbf{x}(\boldsymbol{\xi},\phi)=(X,Y)^{\mathrm T}$. Here, $\boldsymbol{\xi}$ serves only to label the material points and remains unchanged throughout field-line propagation, while $\mathbf{x}$ denotes the physical position of a material point on the current section. The material grid on an intermediate section therefore need not remain regular and may undergo substantial stretching, compression, shear, and bending. Consider a target starting section $\phi_s=\phi_0+\delta\phi$, offset from the reference section by $\delta\phi$, and a final section $\phi_f$ reached after the prescribed FTLE integration length. The toroidal offset $\delta\phi$ and the FTLE integration length are distinct quantities: $\delta\phi$ denotes only the toroidal displacement of the current starting section from the reference section, whereas the FTLE integration length is determined by the field-line trajectory connecting $\phi_s$ and $\phi_f$. The calculation spans $n=18$ toroidal periods, and the FTLE is normalized by the actual field-line arc length $T_{\mathrm{arc}}$ over this interval.

For the same material label $\boldsymbol{\xi}$, the material grids on the target starting and final sections are written, respectively, as

\begin{equation}
\mathbf{x}_s(\boldsymbol{\xi})=\mathbf{x}(\boldsymbol{\xi},\phi_s),
\qquad
\mathbf{x}_f(\boldsymbol{\xi})=\mathbf{x}(\boldsymbol{\xi},\phi_f).
\label{eq:15}
\end{equation}

\noindent Their Jacobians with respect to the same material coordinates are defined as

\begin{equation}
\mathbf{J}_s
=
\frac{\partial\mathbf{x}_s}
{\partial\boldsymbol{\xi}},
\qquad
\mathbf{J}_f
=
\frac{\partial\mathbf{x}_f}
{\partial\boldsymbol{\xi}}.
\label{eq:16}
\end{equation}

\noindent Here, $\mathbf{J}_s$ describes the geometrical deformation accumulated as the material grid propagates from the reference section to the current starting section, while $\mathbf{J}_f$ describes the total deformation of the same material grid after propagation to the final section. Numerically, the finite-difference evaluation of $\mathbf{J}_s$ and $\mathbf{J}_f$ uses displacements between neighboring material points in the section's physical coordinates $(X,Y)$ as numerators and grid spacings in the same fixed material coordinates $\boldsymbol{\xi}$ as denominators. A linear rescaling of the material labels affects both $\mathbf{J}_s$ and $\mathbf{J}_f$ and cancels in this chain-rule product. The FTLE calculation requires the local deformation gradient from the current physical starting point $\mathbf{x}_s$ to the endpoint $\mathbf{x}_f$:

\begin{equation}
\mathbf{F}_s^f
=
\frac{\partial\mathbf{x}_f}
{\partial\mathbf{x}_s}.
\label{eq:17}
\end{equation}

\noindent Since the endpoint satisfies $\mathbf{x}_f=\boldsymbol{\Phi}_s^f(\mathbf{x}_s)$, where $\boldsymbol{\Phi}_s^f$ is the mapping function between $\mathbf{x}_s$ and $\mathbf{x}_f$, the chain rule gives

\begin{equation}
\mathbf{J}_f
=
\mathbf{F}_s^f\mathbf{J}_s.
\label{eq:18}
\end{equation}

\noindent The central relation for the chain-rule reconstruction is therefore

\begin{equation}
\boxed{
\mathbf{F}_s^f
=
\mathbf{J}_f\mathbf{J}_s^{-1}
},
\label{eq:19}
\end{equation}

\noindent which describes the local deformation gradient mapping physical displacements on the starting section to those on the final section. Multiplication from the right by $\mathbf{J}_s^{-1}$ removes the deformation history between the reference and current starting sections, retaining only the actual local deformation over the FTLE integration interval $\phi_s\rightarrow\phi_f$. If the material mapping is locally invertible, the deformation gradient obtained by chain-rule reconstruction is theoretically equivalent to the result obtained by direct calculation, in which a new regular physical grid is released on the $\phi_s$ section and the field lines are traced independently, i.e., $\mathbf{F}_{\mathrm{chain}}=\mathbf{F}_{\mathrm{direct}}$.

Thus, the proposed method reuses the same set of long field-line trajectories with fixed material labels, rather than an FTLE field previously calculated on a particular section. For each new target section, $\mathbf{J}_s$ and $\mathbf{J}_f$ are reconstructed from the corresponding positions $\mathbf{x}_s$ and $\mathbf{x}_f$, and the Cauchy--Green tensor and FTLE are then calculated. Once $\mathbf{F}_s^f$ is obtained, the Cauchy--Green tensor is constructed according to the definition in Sec.~\ref{sec:2.4}, and its largest eigenvalue $\lambda_{\max}$ is used to calculate the FTLE:

\begin{equation}
\mathbf{C}=\left(\mathbf{F}_s^f\right)^{\mathrm{T}}\mathbf{F}_s^f,
\qquad
\sigma=\frac{\ln\lambda_{\max}}{2T_{\mathrm{arc}}}.
\label{eq:20}
\end{equation}

This procedure yields FTLE fields with the same physical definition on different toroidal sections. Their high-value ridges can subsequently be used to identify candidate LCS. The numerical implementation requires attention to the following points. (1) The topological adjacency of the material grid must be preserved: the same material index must always refer to the same field line on different sections, and the same structured material neighbors must be used when calculating $\mathbf{J}_s$ and $\mathbf{J}_f$. (2) After propagation from the $\phi_0$ section to the $\phi_1$ section, the cross-sectional shape formed by the field lines initially sampled on a uniform grid on the reference section may become substantially deformed, as shown in Fig.~\ref{fig:7}(b). Some regions on the $\phi_1$ section may consequently be empty, and the FTLE reconstructed by this method cannot reveal the structures in those empty regions. (3) In regions undergoing substantial stretching, compression, shear, and bending, such as the yellow region in Fig.~\ref{fig:7}(b), $\det(\mathbf{J}_s)\neq 0$ may hold while the condition number is much greater than 1. This number is defined as the ratio of the largest to the smallest singular value. The local mapping is then mathematically invertible, but relative finite-difference errors can be greatly amplified.

\subsection{Numerical validation of the chain-rule reconstruction}\label{sec:4.2}

The chain-rule identity in Eq.~\eqref{eq:19} holds exactly wherever the material mapping is locally invertible. In practice, the principal limitation is the extent to which the discrete material grid resolves the deformation induced by the mapping. Strong stretching, compression, or shear can substantially increase the condition number of $\mathbf{J}_s$, rendering $\mathbf{J}_s^{-1}$ more sensitive to finite-difference errors, field-line integration errors, and errors in locating the field-line intersections with a section. Assessing the range over which the reconstruction remains numerically reliable therefore requires joint consideration of the grid geometry, Jacobian conditioning, spatial resolution, field-line tracing step size, and coverage of the target region.

\begin{figure*}[tp]
\centering
\includegraphics[width=\MainFigureWidth,height=180mm,keepaspectratio]{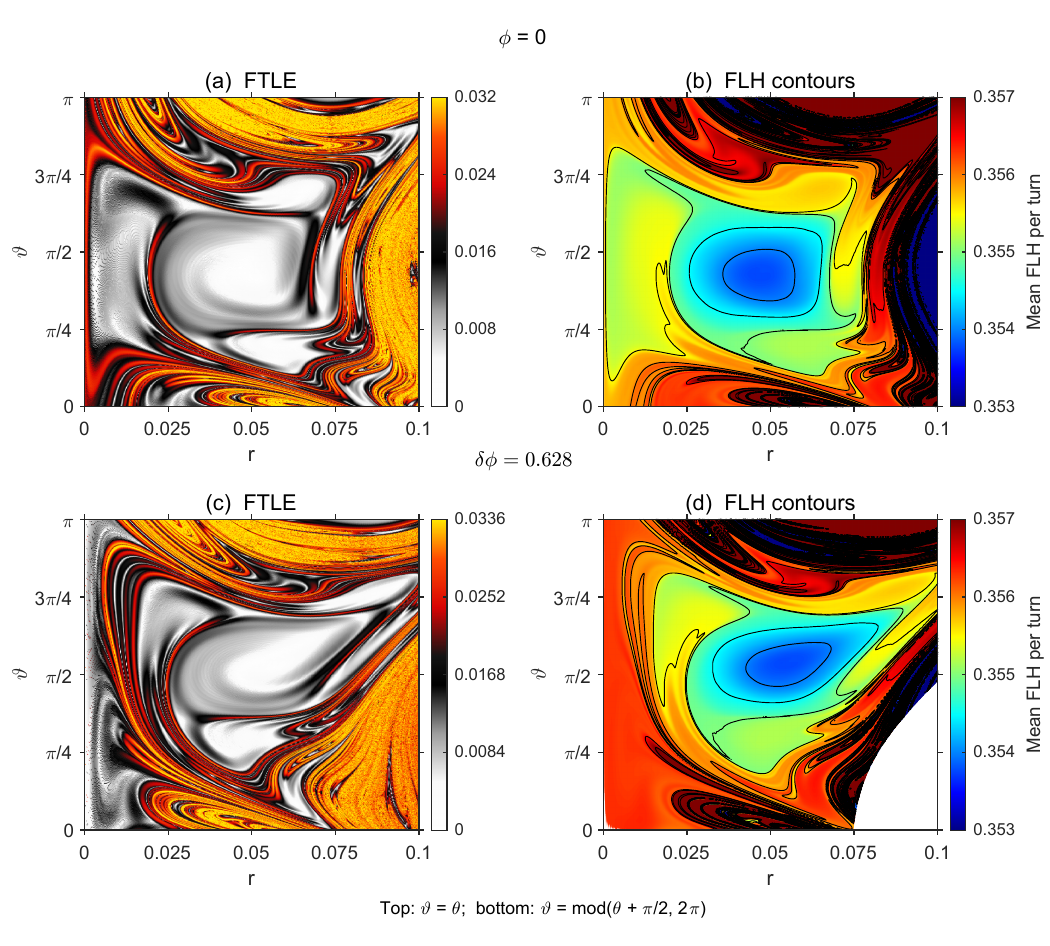}
\caption{FTLE and FLH distributions around the $m/n=1/8$ secondary island in the SHAx2 state. Panels (a) and (b) correspond to the reference section at $\phi=0$, and panels (c) and (d) to the reconstruction section at a toroidal offset of $\delta\phi\simeq0.628$. The left column shows the FTLE from direct field-line tracing; the right column shows the FLH labels assigned on the initial section and carried by the material points, together with their contours. The FLH is averaged over 18 turns in the Coulomb gauge. The angular coordinate is $\vartheta=\theta$ in the top row and $\vartheta=\operatorname{mod}(\theta+\pi/2,2\pi)$ in the bottom row; only $0\leq\vartheta\leq\pi$ is shown.}
\label{fig:8}
\end{figure*}

To quantify these limitations, we use the spatial structure of the field-line helicity (FLH) to identify the parts of the material grid that warrant closer examination. Figure~\ref{fig:8} compares the FTLE and FLH distributions around the $m/n=1/8$ secondary island on the reference and reconstruction sections; regions of high FTLE coincide closely with regions of steep FLH gradients. Guided by this correspondence, we select on the reference section a set of nested FLH contours enclosing the secondary island, propagate the enclosed material points under the field-line mapping, and use the resulting material regions to monitor the grid deformation.

As the relative phase between the dominant $m/n=1/7$ island and the secondary $m/n=1/8$ island varies, the material grid is most severely distorted near the outer boundary of the secondary island. We therefore focus on the annular band bounded on the reference section by the FLH contours $h_0=0.35400$ and $h_0=0.35550$. To quantify how well the grid resolves local structure in this band, we introduce two measures: the relative grid scale and the fraction of cells with orientation defects.

On the reference section, grid points are distributed uniformly on the two contours and within the band between them. Each point is mapped along its field line to the section $\phi_s$ and retains its original poloidal index $i$ and radial index $j$. Let $\mathbf{x}_{i,j}=(X_{i,j},Y_{i,j})^{\mathrm{T}}$ denote the Cartesian coordinates of node $(i,j)$ on $\phi_s$. The local grid scale is defined as the longer of the two grid edges emanating from that node in the directions of increasing $i$ and $j$: $\ell_{\max}(i,j)=\max\!\left\{\lVert\mathbf{x}_{i+1,j}-\mathbf{x}_{i,j}\rVert_2,\,\lVert\mathbf{x}_{i,j+1}-\mathbf{x}_{i,j}\rVert_2\right\}$. Both edge lengths are Euclidean distances between neighboring field-line intersections in the $(X,Y)$ plane of the current section. On the same section, let $A_{\mathrm{in}}$ and $A_{\mathrm{out}}$ denote the areas enclosed by the inner and outer boundaries of the band, respectively, and let $L_{\mathrm{in}}$ and $L_{\mathrm{out}}$ denote their perimeters. The effective width of the band is defined as its area divided by the mean perimeter of its two boundaries: $w_{\mathrm{eff}}=2(A_{\mathrm{out}}-A_{\mathrm{in}})/(L_{\mathrm{out}}+L_{\mathrm{in}})$.

\begin{figure*}[tp]
\centering
\includegraphics[width=140mm,height=180mm,keepaspectratio]{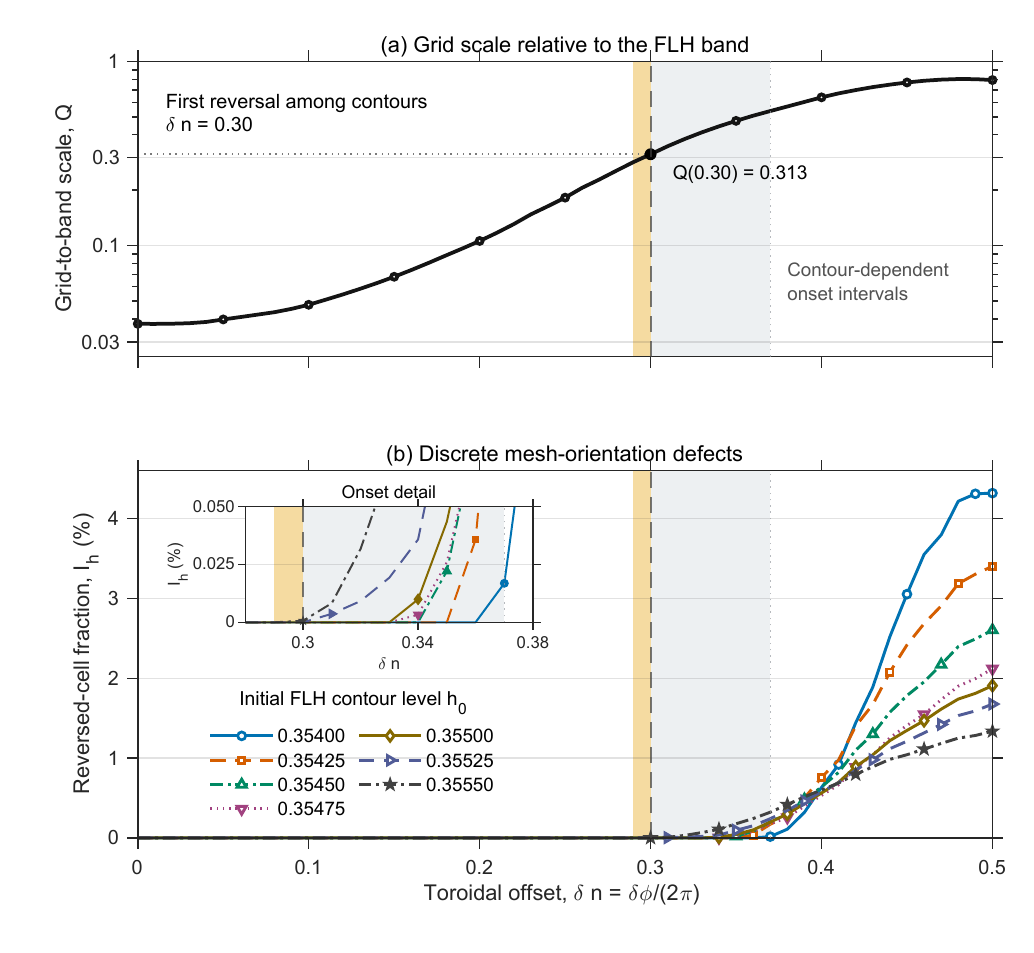}
\caption{FLH-based material-grid diagnostics as a function of the toroidal offset $\delta n=\delta\phi/(2\pi)$. (a) Ratio of grid scale to band width, $Q=P_{95}(\ell_{\max})/w_{\mathrm{eff}}$, for the material band initially bounded by the contours $h_0=0.35400$ and $0.35500$, where $\ell_{\max}$ is the longer of the two local grid edges and $w_{\mathrm{eff}}$ is the effective width of the band. (b) Fraction $I_h$ of cells with an orientation reversal or degeneracy in each of the seven material regions enclosed by the nested contours. The inset enlarges the interval in which defects first appear. The dashed line marks the first detected defect at $\delta n=0.30$, where $Q=0.313$. Gold shading marks the sampling interval $(0.29,0.30]$ that brackets this onset; gray shading spans the onset intervals for all the seven individual contours, from $h_0=0.35400$ to $h_0=0.35550$.}
\label{fig:9}
\end{figure*}

The relative grid scale shown in Fig.~\ref{fig:9}(a) is $Q=P_{95}(\ell_{\max})/w_{\mathrm{eff}}$, where $P_{95}(\ell_{\max})$ is the 95th percentile of $\ell_{\max}$ over all nodes in the band on the current section; a larger $Q$ thus indicates a coarser grid relative to the band width. To test cell orientation, we split each quadrilateral cell into two triangles along the diagonal joining nodes $(i+1,j)$ and $(i,j+1)$ and compute the signed area of each triangle on $\phi_0$ and $\phi_s$ with the same vertex ordering on both sections. A sign change indicates an orientation reversal, and a vanishing area on $\phi_s$ indicates a degenerate triangle. A quadrilateral is counted once as a cell with an orientation defect if either or both of its triangles are reversed or degenerate. Let $N_{\mathrm{def},h}(\phi_s)$ be the number of such quadrilaterals and $N_h$ the total number of cells in the material region enclosed by the initial contour $h_0$. The fraction plotted in Fig.~\ref{fig:9}(b) is $I_h(\phi_s)=N_{\mathrm{def},h}(\phi_s)/N_h$.

Figure~\ref{fig:9} shows that, as the toroidal offset $\delta n=\delta\phi/(2\pi)$ increases, the material-grid scale grows relative to the characteristic width of the tracked FLH structure, and cells with orientation defects appear at larger offsets. The first defect is detected on the sampled section at $\delta n=0.30$, where $Q=0.313$. Such defects introduce large numerical errors into the FTLE calculation. For this magnetic-field snapshot and discretization, these results indicate that the material grid begins to lose its ability to resolve local deformation adequately for $\delta n>0.30$.

\begin{figure*}[tp]
\centering
\includegraphics[width=\MainFigureWidth,height=180mm,keepaspectratio]{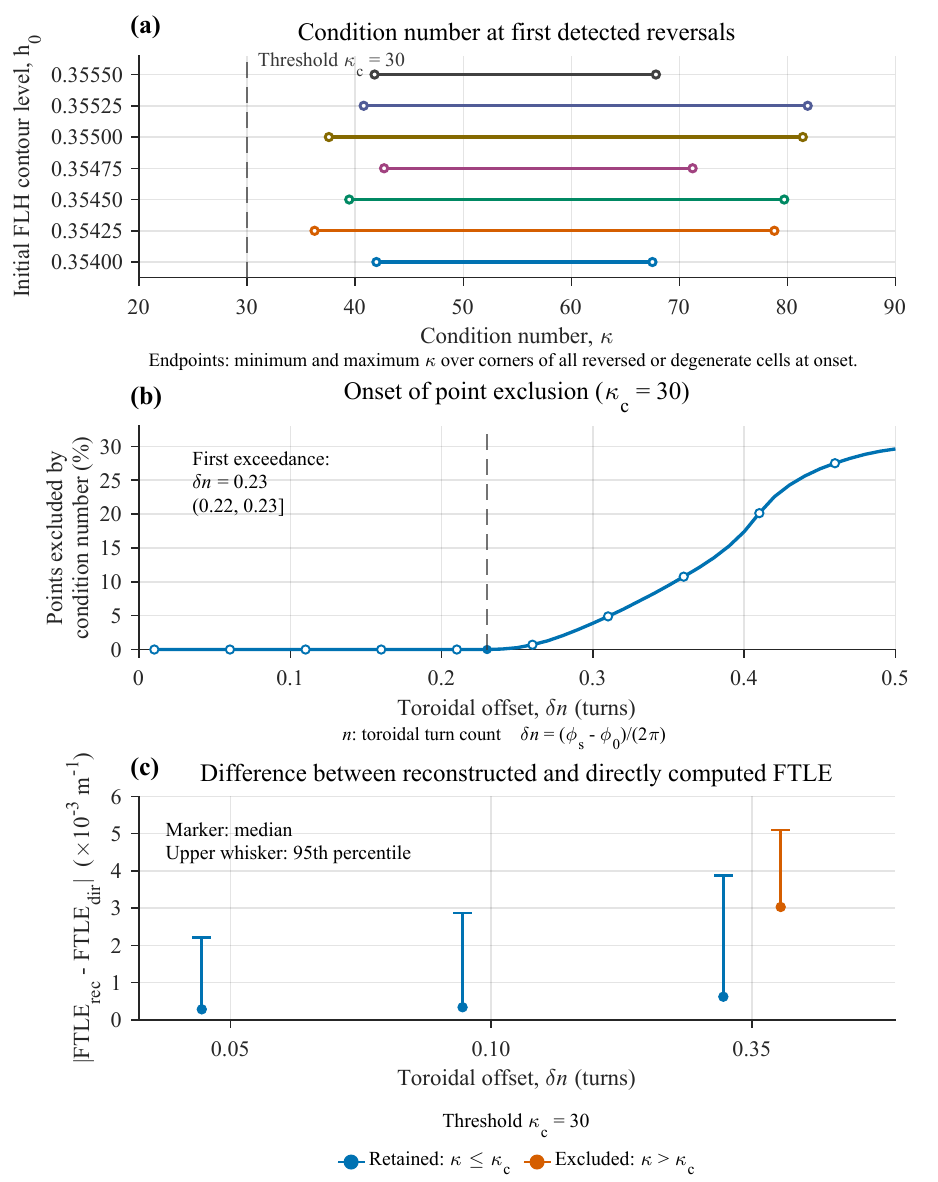}
\caption{Assessment of condition-number screening for the present discretization, with $\kappa=\operatorname{cond}(\mathbf{J}_s)$. (a) Range of condition numbers at the corner nodes of the first cells to undergo an orientation reversal in each FLH-defined region. (b) Fraction of material-grid nodes with $\kappa>30$ in the region $r\leq0.1\,\mathrm{m}$; the first exclusion occurs at the sampled offset $\delta n=0.23$. (c) Absolute difference between the reconstructed and directly computed FTLE at matched locations on the three sections $\delta n\approx0.05$, $0.1$, and $0.35$. Blue and orange denote retained and excluded samples, respectively. Filled markers indicate medians, and the upper ends of the whiskers mark the 95th percentiles.}
\label{fig:10}
\end{figure*}

We use these discrete orientation defects to assess a screening criterion based on the condition number of $\mathbf{J}_s$. Figure~\ref{fig:10}(a) shows the range of raw condition numbers at the corner nodes of the affected cells when an orientation defect is first detected in each of the seven nested material regions; all of these values exceed the empirical threshold $\kappa_c=30$. When this threshold is used to determine the toroidal range for LCS reconstruction, the first material-grid node with $\kappa>30$ is found at $\delta n=0.23$, placing the first exceedance in the interval $(0.22,0.23]$ [Fig.~\ref{fig:10}(b)]. This precedes the first orientation defect in Fig.~\ref{fig:9}, indicating that, for this case, the condition number provides a more conservative indicator of grid distortion.

For the SHAx2 state, we take $\phi=0$ as the reference section and $\phi=\delta\phi$ as the reconstruction section. Over $0\leq r\leq0.1\,\mathrm{m}$ and $0\leq\theta\leq2\pi$, we compare the FTLE field computed directly from field lines launched on the reconstruction section with that reconstructed from reference-section trajectories. This comparison provides numerical criteria for assessing the reconstruction. In particular, to assess the numerical agreement between the chain-rule reconstruction and the independent calculations, we compare FTLE values point by point at matched locations on three sections for which direct calculations are available, namely $\delta n\approx0.05$, $0.1$, and $0.35$ [Fig.~\ref{fig:10}(c)]. All comparisons use the same 18-turn integration window and arc-length normalization. For retained samples satisfying $\kappa\leq30$, the median absolute differences between the reconstructed and the directly computed FTLE values are $2.82\times10^{-4}$, $3.38\times10^{-4}$, and $6.21\times10^{-4}\,\mathrm{m}^{-1}$, respectively. Thus, for these three sections and this discretization, the two calculations agree well overall in the retained regions, although their differences tend to increase with toroidal offset. At $\delta n\approx0.35$, the errors for samples with $\kappa>30$ are markedly larger than those for samples with $\kappa<30$.

\begin{figure*}[tp]
\centering
\includegraphics[width=\MainFigureWidth,height=143mm,keepaspectratio]{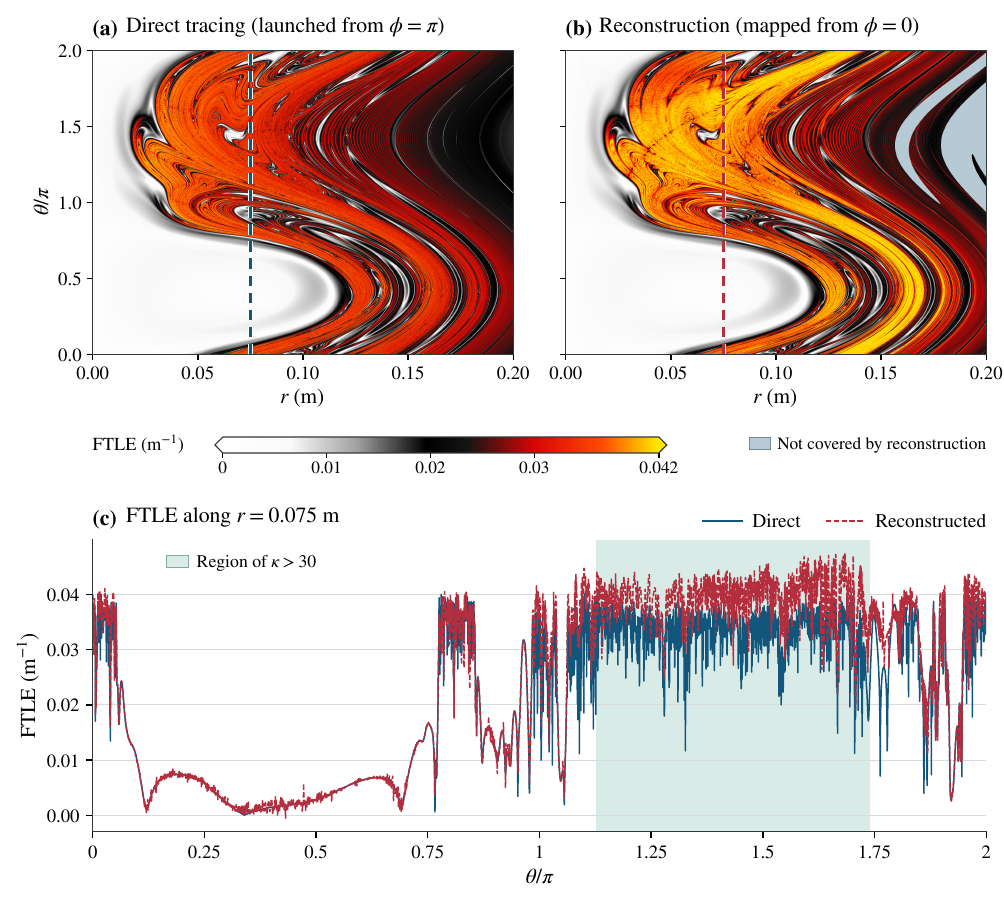}
\caption{Comparison of the directly computed and reconstructed FTLE on the $\phi=\pi$ section in the SHAx2 state. Both calculations use an 18-turn integration window and are normalized by the field-line arc length. (a) FTLE obtained by tracing field lines directly from the $\phi=\pi$ section. (b) FTLE reconstructed on the $\phi=\pi$ section from field lines launched on the $\phi=0$ reference section; blue-gray shading denotes the region not covered by the reconstruction. (c) Poloidal FTLE profiles at $r=0.075\,\mathrm{m}$, the radius marked by dashed lines in (a) and (b). Solid blue and dashed red curves show the direct and reconstructed results, respectively; cyan shading denotes the region where $\kappa>30$.}
\label{fig:piFTLE}
\end{figure*}

Figure~\ref{fig:piFTLE} compares the two calculations at $\delta n\approx0.5$ with the same discretization. Panel (a) shows the FTLE computed directly on the $\phi=\pi$ section, and panel (b) shows the FTLE reconstructed on the same section from field lines launched at $\phi=0$. The FTLE values differ noticeably over parts of the section. The poloidal profiles at $r=0.075\,\mathrm{m}$ [Fig.~\ref{fig:piFTLE}(c)] show where the two methods diverge: well above the condition-number threshold, i.e., $\kappa>30$, the reconstructed FTLE is generally higher than the directly computed FTLE, whereas below the threshold the differences are much less apparent.

The chain rule relates the derivatives of the field-line map in material and physical coordinates. It enables local reconstruction on successive sections from field lines launched on a few reference sections, in place of a separate FTLE calculation on every section. Provided that the material mapping remains locally invertible, regions of steep FLH gradients locate the part of the grid most severely distorted by toroidal propagation. When $\kappa$ in this region remains below the threshold ($\kappa_c=30$ for this snapshot and discretization), both grid diagnostics---the relative grid scale and the fraction of cells with orientation defects---indicate adequate resolution over a finite toroidal interval. Within that interval, the grid resolves local structures, and the reconstructed FTLE differs little from the directly computed FTLE. For a different magnetic field or discretization, the corresponding threshold $\kappa_c$ can be determined anew; data from a single high-resolution reference section can then be used to reconstruct the three-dimensional FTLE field over a toroidal interval around it. This provides a scalable means of constructing high-resolution three-dimensional FTLE fields efficiently.

\subsection{Three-dimensional LCS reconstruction and three-dimensional flux-tube structure}\label{sec:4.3}
\enlargethispage{\baselineskip}

Using $\phi=0$ as the reference section, we reconstruct the three-dimensional FTLE field over a finite toroidal interval, extract FTLE ridges on successive toroidal sections through the $m/n=1/8$ secondary-island region, and assemble them into three-dimensional candidate LCS. We then compare the spatial distribution of these structures with the results of the other two diagnostics.

\begin{figure*}[tp]
\centering
\includegraphics[width=\MainFigureWidth,height=185mm,keepaspectratio]{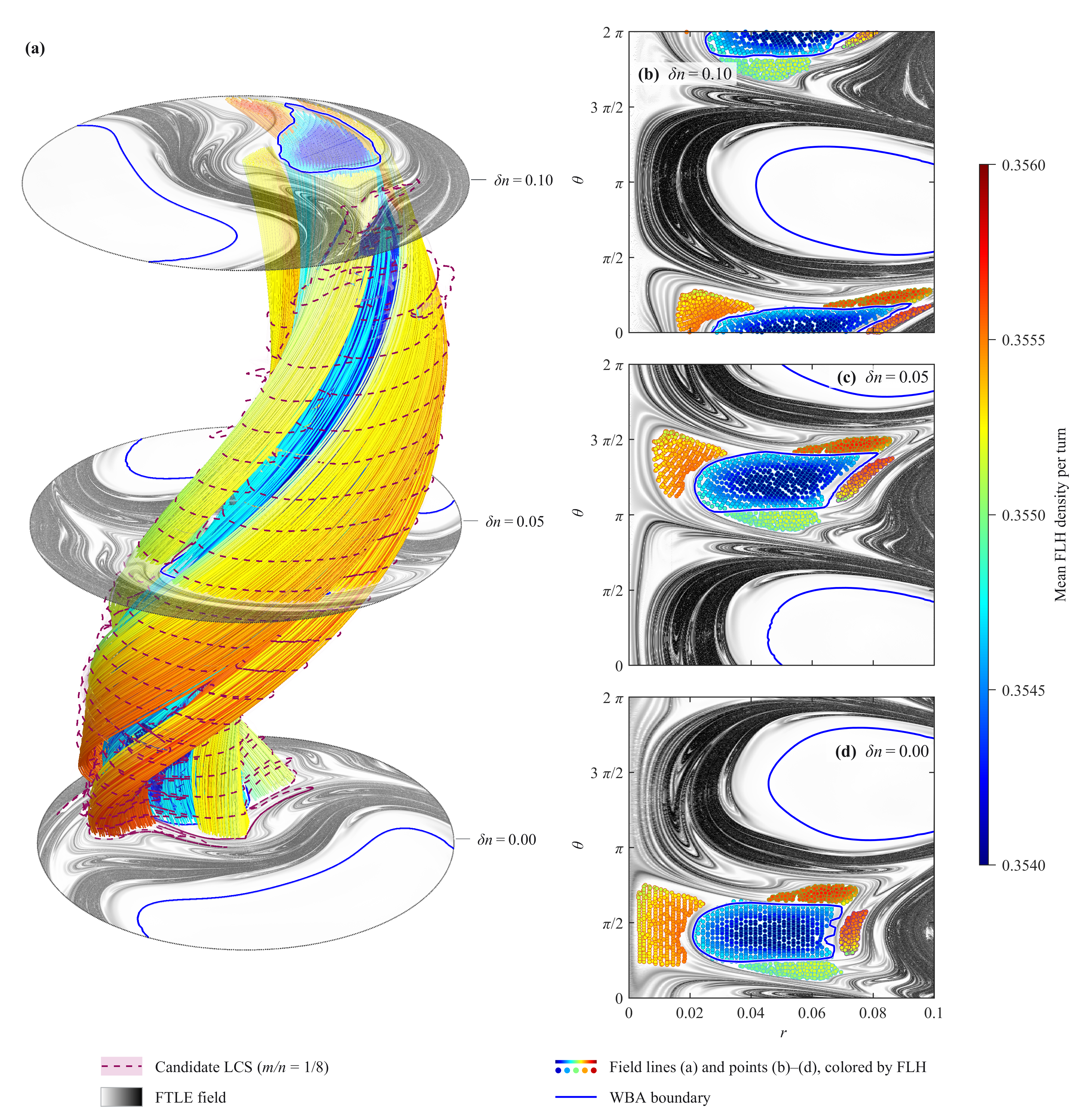}
\caption{Three-dimensional comparison of candidate LCS, FLH-labeled field lines, and WBA boundaries in the SHAx2 state. (a) Stacked sections showing the candidate LCS (magenta), field lines colored by their mean FLH per turn on the initial section, and the boundaries of the regular-trajectory regions identified by WBA on three fixed sections (blue). (b)--(d) Cross sections at nominal offsets $\delta n=0.10$, $0.05$, and $0.00$, respectively. Colored points mark field-line intersections with each section, blue curves bound the regular-trajectory regions identified by WBA, and the grayscale background shows the FTLE. The common FLH color scale spans $0.3540$--$0.3560$ and represents 18-turn averages in the Coulomb gauge.}
\label{fig:11}
\end{figure*}

Figure~\ref{fig:11} compares the three diagnostics in the $m/n=1/8$ secondary regular region over the toroidal interval $0\leq\delta n\leq0.1$. Figure~\ref{fig:11}(a) shows the three-dimensional candidate LCS assembled from FTLE ridges on successive sections (dashed magenta curves), field lines colored by their mean FLH per turn, and the boundaries of the regular-trajectory regions identified by WBA on three equally spaced sections (blue curves). Panels (b)--(d) compare the three diagnostics at $\delta n=0.1$, $0.05$, and $0$, respectively.

Both the three-dimensional view and the individual sections show that WBA identifies the boundaries of the dominant $m/n=1/7$ island and the secondary $m/n=1/8$ island, and that it continues to delineate the latter even as its shape changes appreciably with increasing $\delta n$. WBA is, however, less effective at identifying the island chains surrounding the $m/n=1/8$ island, where the trajectories are less regular. FLH draws a different distinction. Field lines within the $m/n=1/8$ island share similar helicity accumulation, as do field lines within each island of the surrounding chains, whereas the helicity accumulation differs appreciably both between the $m/n=1/8$ island and these chains and among the smaller islands within the chains. In the magnetically chaotic region outside the island, the candidate LCS extend toroidally and form multiple continuous or piecewise-continuous helical surfaces around the island, exhibiting a relatively clear three-dimensional envelope and winding structure. The reconstructed candidate LCS also remain in good spatial agreement with the structures identified by the other two diagnostics.

Overall, chain-rule reconstruction on a structured material grid yields a three-dimensional FTLE field from data on a few sections. It offers an efficient way to extend the joint diagnostics from two-dimensional sections to three dimensions, characterizing complex magnetic fields in terms of the field-line regularity, the helicity accumulation along field lines, and the Lagrangian coherent structures in magnetically chaotic regions.

\section{Conclusions and discussion}\label{sec:5}

We have examined three magnetic topologies at different times within a single QSH cycle of an RFP plasma simulation: the double-axis (DAx) state, the SHAx1 state with a pronounced single helical axis, and the SHAx2 state in which secondary modes have grown to appreciable amplitudes. WBA, $\mathrm{LD}_{\mathrm{winding}}$ and $\mathrm{LD}_{\mathrm{FLH}}$, and FTLE/LCS probe three aspects of these fields: field-line regularity, helicity accumulation along field lines, and coherent structures in magnetically chaotic regions. WBA rapidly distinguishes regular trajectories in magnetic islands from irregular trajectories in chaotic regions. $\mathrm{LD}_{\mathrm{winding}}$ characterizes the mean winding within regular islands and its association with resonant-mode structures, whereas the winding distribution is fragmented in regions of irregular trajectories. $\mathrm{LD}_{\mathrm{FLH}}$ measures the helicity accumulated along individual field lines and distinguishes regions with similar mean winding but different helicity values. The FTLE analysis shows that, even within a magnetically chaotic region, the strength of local field-line separation can vary and the organized finite-time dynamical structures can exist. This dynamical skeleton embedded in the chaotic field coincides spatially with regions of rapid magnetic-field variation.

A comparison of the three representative stages further shows that dominance of the $m/n=1/7$ mode does not imply that the SHAx magnetic field has developed a simple, complete structure of nested magnetic surfaces. A relatively intact region of regular magnetic flux can persist within the main helical core, while extensive regions of irregular field lines, local regular islands associated with secondary resonances, and multiscale finite-length separation structures can coexist around it. As secondary components such as $m/n=1/8$ grow relative to the dominant mode, new local regular regions emerge; concurrently, the winding structures, FLH partitions, and FTLE ridge networks between the dominant and secondary islands become more complex. Pronounced differences in the shapes and relative positions of these structures across toroidal sections indicate substantial toroidal nonuniformity of the magnetic topology at this stage.

The $\mathrm{LD}_{\mathrm{FLH}}$ results show that the field-line helicity is relatively smooth and uniform within regular flux tubes, whereas steeper gradients and finer structures occur between distinct field-line populations. This observation is consistent with previous FLH studies of magnetic reconnection and relaxation, in which field-line helicity can be redistributed among local magnetic-flux regions and become more uniform within flux tubes. On finite-length open field lines, FLH depends on the gauge chosen for the vector potential. We therefore restrict our interpretation to the spatial partitioning, gradients, relative uniformity, and relative changes evaluated in the same Coulomb gauge and under the same boundary conditions, and we do not interpret FLH as a gauge-independent local magnetic-helicity density.

For three-dimensional reconstruction, we have proposed a framework for computing the FTLE on multiple sections using a structured material grid and the chain rule for mapping Jacobians. Its central relation, $\mathbf{F}_s^f=\mathbf{J}_f\mathbf{J}_s^{-1}$, follows from expressing the physical mapping in material coordinates. The relation is exact wherever the material mapping is locally invertible; its numerically reliable range, however, depends on the deformation of the discrete grid, Jacobian conditioning, spatial resolution, field-line tracing accuracy, and coverage of the target region. We use steep FLH gradients to locate the regions of greatest grid distortion during toroidal propagation. The grid scale and discrete orientation defects in these regions provide a means of assessing the condition-number threshold for a given discretization and thereby determining the toroidal interval over which the grid satisfies that threshold. The error analysis and the comparison with direct calculations support $\kappa_c=30$ as a conservative empirical screening threshold in this case. Both $\kappa_c=30$ and the corresponding toroidal extent, marked here by the first threshold exceedance at $\delta n=0.23$, depend on the magnetic-field snapshot, reference section, material grid, and numerical parameters; for other cases, they can be determined separately by the same procedure.

The joint WBA--LD--LCS diagnostics show where different measures can identify the same magnetic structures and how each measure contributes to their interpretation. Chain-rule reconstruction on a material grid provides an efficient way to extend this analysis from two to three dimensions. Future work could examine a wider range of reference sections and evolutionary stages and combine direct transport diagnostics with more stringent variational criteria for LCS. This would allow a quantitative assessment of how the FLH redistribution, the finite-time dynamical structures, and the transport are related during magnetic reconnection and relaxation processes.

\section*{Acknowledgments}

We are grateful to all members of the KTX group and to the NIMROD team. This work was supported by the National Magnetic Confinement Fusion Energy Development Program of China (Grant Nos. 2025YFE03060002 and 2019YFE03050004), and U.S. Department of Energy (Grant No. DE-FG02-86ER53218). The computing work in this paper was supported by the Supercomputing Center of USTC and the Public Service Platform of High Performance Computing by Network and Computing Center of HUST.

\section*{Author Declarations}

\subsection*{Conflict of Interest}

The authors have no conflicts to disclose.

\section*{Data Availability}

The data that support the findings of this study are available from the corresponding author upon reasonable request.

\section*{References}
\bibliography{main}
\end{document}